\documentclass[11pt]{article}
\usepackage[utf8]{inputenc}
\usepackage[T1]{fontenc}
\usepackage[a4paper,margin=2.5cm]{geometry}
\usepackage{amsmath,amssymb,amsthm}
\usepackage{graphicx,booktabs}
\usepackage[round]{natbib}
\usepackage{authblk}
\usepackage[hidelinks]{hyperref}

\usepackage{bm}

\title{Profile likelihood-based sequential design with early stopping for measurement times in nonlinear differential equation models}  
\author[1]{Julian W\"asche}

\author[1,2]{Christiane Fuchs\thanks{Corresponding author: christiane.fuchs@uni-bielefeld.de}}

\affil[1]{Faculty of Business Administration and Economics, Bielefeld University, Universit\"atsstraße 25, 33615 Bielefeld, Germany}
\affil[2]{Institute of Computational Biology, Computational Health Center, Helmholtz Munich, Ingolstädter Landstraße 1, 85764 Neuherberg, Germany}

\begin{document}
\maketitle

\begin{abstract}
When investigating a dynamic process empirically, experimental design is essential to select meaningful measurement time points. This is particularly true if experimental data is costly to collect and thus sparse. Common experimental design approaches rely on Fisher information, which may, however, inadequately characterise parameter uncertainty in nonlinear models when only few observations are available. To address this limitation, we adapt two previously proposed design approaches based on profile likelihoods and validation profile likelihoods. The former selects measurement times based on the uncertainty of predicted trajectories, while the latter assesses how additional measurements affect parameter uncertainty. We embed these criteria in a design procedure which sequentially proposes new measurement times and constantly integrates new data into the decision base. To save resources, we implement a stopping rule that terminates the procedure when sufficient information has been obtained. In a simulation study based on a nonlinear logistic growth model, we evaluate the two novel experimental design approaches against a Fisher information-based D-optimal design and two heuristic time-selection strategies. We find that the profile likelihood-based approach is more effective than the comparators at reducing parameter uncertainty, while the validation profile likelihood-based approach and the D-optimal design are more successful in stopping early for efficacy. Our study provides a basis for choosing measurement times in resource-intensive experiments described by nonlinear ordinary differential equation models, where the priorities of improving parameter estimates and supporting an experimental decision may favour different designs.
\end{abstract}


\section{Introduction}\label{sec:intro}

Experiments are a central part of research in the natural sciences, social sciences, and technology. They generate data from which new insights can be empirically derived. While large amounts of data are nowadays collected in many contexts, there are several cases, in particular biology, medicine, or engineering, in which experimental data collection remains costly, time-consuming, or otherwise challenging \citep{Liepe2013,Sertkaya2016,Montgomery2020}. Careful planning is essential to ensure that experiments yield statistically informative data. This preliminary step is commonly referred to as ``experimental design'' or ``design of experiments'' \citep{Montgomery2020}. Such a design encompasses several components that need to be specified by the experimentalists. Experimental designs in systems biology may, for example, specify the observables, the choice of external perturbations, the allocation of measurement times, and the replication of measurements. Researchers aim to optimise the specification of the design components such that resources are used efficiently \citep{Kreutz2009}. Within the scope of this work, we focus on the selection of measurement times for natural processes observed over time.

Mathematical models are often used to describe how natural processes evolve over time. Unknown model parameters are estimated from observed data, and the choice of measurement times can affect how precisely they are estimated. One of the most common design optimisation approaches in that context relies on information criteria such as the D-, A-, or E-criterion. These criteria are defined as functions of the Fisher information matrix (FIM) of the model parameters \citep{Pukelsheim2006,Atkinson2007}. Under regularity conditions, the inverse FIM provides a lower bound on the covariance matrix of unbiased estimators according to the Cramér--Rao inequality \citep{Fedorov2014}. It is often used as a local or asymptotic approximation of parameter uncertainty \citep{Pronzato2008}. Thus, the optimisation of an information criterion with respect to design components aims at reducing the uncertainty of parameter estimates. As this design approach is applicable to a wide range of models, it is used in various fields, such as systems biology \citep[e.\,g.][]{Banga2008,Bandara2009}, pharmacokinetics \citep[e.\,g.][]{Duffull2005,Rodriguez-Diaz2014}, and engineering and optimal control \citep[e.\,g.][]{Franceschini2008,Sager2013}, as well as within a Bayesian framework in systems biology \citep[e.\,g.][]{Overstall2020} and choice modelling \citep[e.\,g.][]{Mao2025}. 

Information criteria are particularly useful for optimising experimental designs for linear regression models \citep{Pukelsheim2006,Atkinson2007}. For these models with normally distributed errors and known error covariance, the FIM is typically independent of the unknown regression coefficients and, consequently, information criteria can be optimised without the need to specify values for these coefficients \citep{Fedorov2014, Montgomery2020}. For nonlinear models, however, the FIM generally depends on the unknown parameters \citep{Box1959,Fedorov2014}. Parameter values, which may be obtained from preliminary estimates, are therefore required for design optimisation, which may result in a design that is locally optimal with respect to the assumed parameter configuration \citep{Pronzato2008, Fedorov2014}. Moreover, the inverse FIM may provide an inaccurate approximation of parameter uncertainty for small sample sizes \citep{Raue2009}. As a consequence, FIM-based design criteria may yield suboptimal designs when the local approximation provided by the FIM does not adequately capture the relevant parameter uncertainty \citep{Manesso2017}.

To address these limitations, we adapt two existing approaches for proposing meaningful measurement times: a profile likelihood-based design approach (hereafter, the PL-based approach) and a validation profile likelihood-based design approach (hereafter, the VPL-based approach). Profile likelihoods (in short: PLs) are commonly used to compute confidence intervals for parameters of ordinary differential equation (ODE) models, particularly in systems biology \citep{Raue2009,Raue2010}. Compared with covariance approximations, PL-based confidence intervals can provide a more reliable characterisation of parameter uncertainty in nonlinear ODE models and small-sample settings \citep{Wieland2021,Toensing2023}. The PL-based approach selects measurement times at which the uncertainty of predicted trajectories is largest, as assessed using parameter values within PL-based confidence intervals \citep{Steiert2012}. The original approach was used in the best-performing submission to the DREAM6 \textit{Estimation of Model Parameters challenge} \citep{Steiert2012}. Related work by \cite{Kreutz2009} introduces prediction confidence intervals to identify meaningful designs. The VPL-based approach takes the reverse perspective. While the PL-based approach assesses how parameter uncertainty affects model prediction, the VPL-based approach investigates the potential impact of candidate measurements on parameter uncertainty using validation profile likelihoods \citep[in short: VPLs;][]{Kreutz2012,Litwin2022}. This perspective is particularly relevant when the aim is to reduce uncertainty of parameter estimates through additional measurements. Since both approaches, like FIM-based designs, require initial parameter estimates, we embed the design approaches in a sequential design scheme. Starting from a small initial data set, the procedure iteratively augments the data by alternating between parameter estimation and experimental design optimisation to collect additional measurements \citep{Atkinson2007,Pronzato2008}. We define a stopping rule that terminates the sequential procedure before a pre-defined maximum number of iterations is reached. Meeting this rule indicates that the experimental goal has already been achieved, which corresponds to stopping for efficacy \citep{Jennison2025}. 

We evaluate the PL- and the VPL-based approaches in a simulation study motivated by preclinical trials with mice investigating gene knockout intended to inhibit the growth of leukaemia cell populations \citep{Bahrami2023,Ghalandary2023}. Conclusions about gene knockout effects are drawn via hypothesis tests on the kinetic parameters of the assumed mathematical model \citep{Waesche2026}. For the considered type of experiment, sample sizes are typically small because of experimental constraints, costs and ethical considerations. Taking additional measurements therefore involves a trade-off between limiting resource use and gaining more information through further data. To assess the performance of the PL- and the VPL-based approaches, we compare them with a D-optimal design, based on the the most widely used information criterion \citep{Fedorov2014}, and two heuristic strategies: selecting late measurement times, as is often done in practice, and selecting evenly spaced measurement times.

In our simulation study, we find that variants of the PL-based approach more consistently yield finite confidence intervals, particularly for growth parameters, and decrease their mean lengths over subsequent steps. In contrast, variants of the D-optimal design and the heuristic strategies meet the rule for early stopping for efficacy more often at single sequential steps in the weak-effect scenario. Moreover, these design strategies yield fewer false-positive classifications than the PL-based variants in the no-effect scenario.

The structure of the article is as follows: In Section~\ref{sec:basics}, we present our ODE model framework and related statistical methods, e.\,g.\ maximum likelihood estimation, the FIM and PLs. We introduce the related experimental design methods, the experimental evaluation and stopping rule in Section~\ref{sec:design}. The application to preclinical gene knockout experiments of leukaemia cells follows in Section~\ref{sec:application}. We conclude with a discussion in Section~\ref{sec:discussion}.

\section{Model framework and statistical methods}\label{sec:basics}

ODEs constitute a versatile class of mathematical models that is frequently used to describe processes evolving over time \citep{Strogatz2018}. The dynamics of a process are characterised by the specific model and its parameters. To infer model parameters from data and quantify their estimates' uncertainty, we outline the concepts of maximum likelihood estimation, Fisher information, and PLs.

\subsection{Model framework}

We consider ODE systems of the form 
\begin{align}\label{basics:ode_general}
	\mathrm{d} \bm{x}(t)=\bm{f}(\bm{x}(t),\bm{\theta})\mathrm{d} t,\quad \bm{x}(0)\in\mathbb{R}^N, 
\end{align}
where the $\mathbb{R}^N$-valued function~$\bm{f}$ defines the process of interest. The deterministic function~$\bm{f}$ is parametrised by a parameter vector $\bm{\theta}\in\mathbb{R}^p$ whose components are typically unknown. The vector~$\bm{\theta}$ may also contain the initial conditions $\bm{x}(0)=(x_1(0),\dots,x_N(0))^{\mathrm T}$ of the state variable~$\bm{x}$ of the ODE system~\eqref{basics:ode_general}.

In practice, only a subset of the state variables in~$\bm{x}$, or mappings of those variables, may be observable. In this work, we consider a single scalar-valued observable $h(\bm x(t),\bm\theta)$ for an $\mathbb{R}$-valued function~$h$. As natural processes usually exhibit random fluctuations, and observations are subject to noise, we assume that measurements at time~$t$ are realisations of the random variable
\begin{align}\label{basics:observable_error}
	Y(t)
    =h(\bm x(t),\bm\theta)+\varepsilon(t),\quad t\ge0,
\end{align}
with $\varepsilon(t)\sim\mathcal{N}(0,\sigma^2)$ and~$\sigma>0$. We assume that the measurement error~$\varepsilon(t)$ is independent and identically distributed for all~$t$. We assume the parameter~$\sigma$ and possible parameters of the observable~$h$ to be included in the parameter vector $\bm\theta\in\mathbb{R}^p$. In Appendix~\ref{sec:extensions}, we outline an extension to a vector-valued observable~$\bm h$ and corresponding statistical handling and design optimisation.

\subsection{Statistical inference}\label{sec:statistics}

In the following, we write $\bm{y}=(y_1,\dots,y_n)^{\mathrm T}$ for data with~$n$ observations taken at time points $t_1,\dots,t_n\in[0,\infty)$, yielding the vector $\bm t=(t_1,\dots,t_n)^{\mathrm T}$. We assume that these observations are independent realisations of $Y(t)$ from Equation~\eqref{basics:observable_error}. In particular, for~$t_i\ne t_j$, $y_i$ and~$y_j$ may or may not stem from the same trajectory of the stochastic process if they agree in the initial condition of the deterministic process~$\bm x$. For the data~$\bm y$, the log-likelihood function of~$\bm\theta$ is given by
\begin{align}\label{basics:log_likelihood}
	\ell(\bm\theta|\bm y)=\sum_{i=1}^n\log \phi\left(y_i\left|h(\bm{x}(t_i),\bm{\theta}),\sigma^2\right.\right),
\end{align}
where $\phi\left(\cdot|h(\bm{x}(t_i),\bm{\theta}),\sigma^2\right)$ is the density function of the normal distribution with mean $h(\bm{x}(t_i),\bm{\theta})$ and standard deviation~$\sigma>0$. We obtain the maximum likelihood estimate~$\hat{\bm{\theta}}$ of~$\bm\theta$ by maximising the log-likelihood~\eqref{basics:log_likelihood}. Using this estimate~$\hat{\bm{\theta}}$, approximate confidence intervals for components of~$\bm\theta$ are typically based on the FIM evaluated at~$\hat{\bm\theta}$. For additive and normally distributed measurement error, the FIM
\begin{align*}
    \bm{\mathcal{I}}(\bm{\theta};\bm t)=\bm J(\bm{\theta};\bm t)^{\mathrm{T}}\cdot \bm J(\bm{\theta};\bm t)
\end{align*}
can be calculated via the Jacobian matrix $\bm J(\bm{\theta};\bm t)\in\mathbb{R}^{n\times p}$ of the least squares functional of the estimation problem. The entries of the Jacobian are given by
\begin{align}\label{basics:jacobian}
    J(\bm{\theta};\bm t)_{i,j}
    =\frac{1}{\sigma}\frac{\mathrm{d}}{\mathrm{d}\theta_j}h(\bm{x}(t_i),\bm{\theta})
    =\frac{1}{\sigma}\left(\sum_{k=1}^N\frac{\partial x_k(t_i)}{\partial\theta_j}\cdot\frac{\partial h(\bm{x}(t_i),\bm{\theta})}{\partial x_k}+\frac{\partial h(\bm{x}(t_i),\bm{\theta})}{\partial\theta_j}
    \right)
\end{align}
for $i=1,\dots,n$ and $j=1,\dots,p$ \citep{Bock2013}. 

For nonlinear ODE models and small-sample settings, however, the inverse of the FIM often reflects parameter uncertainty inadequately, because the FIM may inaccurately approximate the covariance matrix \citep{Kreutz2009}. We therefore utilise PLs rather than the likelihood-based FIM to compute confidence intervals of the model parameters. The PL of a parameter component~$\theta_j$ of~$\bm\theta$ is defined by 
\begin{align}\label{basics:profile}
	\mathrm{PL}_j(q)=\max_{\{\bm{\theta}|\theta_j=q\}}\ell(\bm\theta|\bm y),\quad q\in\Theta_j,
\end{align}
where~$\Theta_j$ denotes the domain of~$\theta_j$ \citep{Raue2009}. That is, $\mathrm{PL}_j(q)$ is computed by setting $\theta_j=q$ and maximising the log-likelihood~$\ell$ with respect to all remaining parameters $\theta_l$, $l\neq j$. Commonly, the PL of~$\theta_j$ is computed for values~$q$ around the maximum likelihood estimate~$\hat\theta_j$, depicting the likelihood surface on the $\theta_j$-axis around~$\hat\theta_j$. It allows to derive an approximate $(1-\alpha)$-confidence interval for~$\theta_j$ by
\begin{align}\label{basics:prof_lik_ci}
	\mathrm{CI}\left(\theta_j;\Delta_{\alpha}\right)
    =\left\{q\in\Theta_j\left|2\cdot\left(\ell(\hat{\bm\theta}|\bm y)-\mathrm{PL}_j(q)\right)\le\Delta_{\alpha}
    \right.\right\},
\end{align}
where $\Delta_{\alpha}$ denotes the $(1-\alpha)$-quantile of an appropriate distribution for $\alpha\in(0,1)$. While \cite{Raue2010} employ the quantile~$\Delta_{\alpha}^{\chi_1^2}$ of the $\chi^2$-distribution with one degree of freedom (in short: $\chi_1^2$-distribution), \cite{Toensing2023} demonstrate that this type of confidence interval tends to underestimate parameter uncertainty for nonlinear ODEs in small-sample settings. For~$\alpha=0.05$, they propose a more conservative adapted threshold $\Delta_{0.05}^{\mathrm{Cant}}=7.16$ based on Cantelli's inequality instead of $\Delta_{0.05}^{\chi_1^2}=3.84$. We make this choice in the remainder of this work.

We further utilise PLs to assess parameter identifiability. If $\mathrm{PL}_j$ exhibits a unique maximum, the parameter~$\theta_j$ is structurally identifiable. Structural non-identifiabilities can be resolved by model re-parametrisations or by fixing parameter values. However, it may still be difficult to unambiguously estimate a structurally identifiable parameter~$\theta_j$ due to insufficient data quantity or quality. If the expression~$2\cdot\left(\ell(\hat{\bm\theta}|\bm y)-\mathrm{PL}_j(q)\right)$ in Equation~\eqref{basics:prof_lik_ci} exceeds the adapted threshold~$\Delta_{0.05}^{\mathrm{Cant}}$ in one direction at most while varying~$q$, the parameter~$\theta_j$ is practically non-identifiable. In contrast, $\theta_j$ is practically identifiable if $\mathrm{CI}\left(\theta_j;\Delta_{0.05}^{\mathrm{Cant}}\right)$ has a finite length \citep{Raue2010,Wieland2021}.

\section{Experimental design}\label{sec:design}

With our experimental design, we aim to select measurement times at which observations of the process~\eqref{basics:observable_error} are assumed to be most meaningful for parameter estimation. This creates a circular dependency: identifying meaningful measurement times requires knowledge of the parameters, while estimating the parameters requires measurements taken at reasonable time points. We address this challenge using an iterative approach.

\begin{figure}
	\centering
	\includegraphics[width=0.7\textwidth]{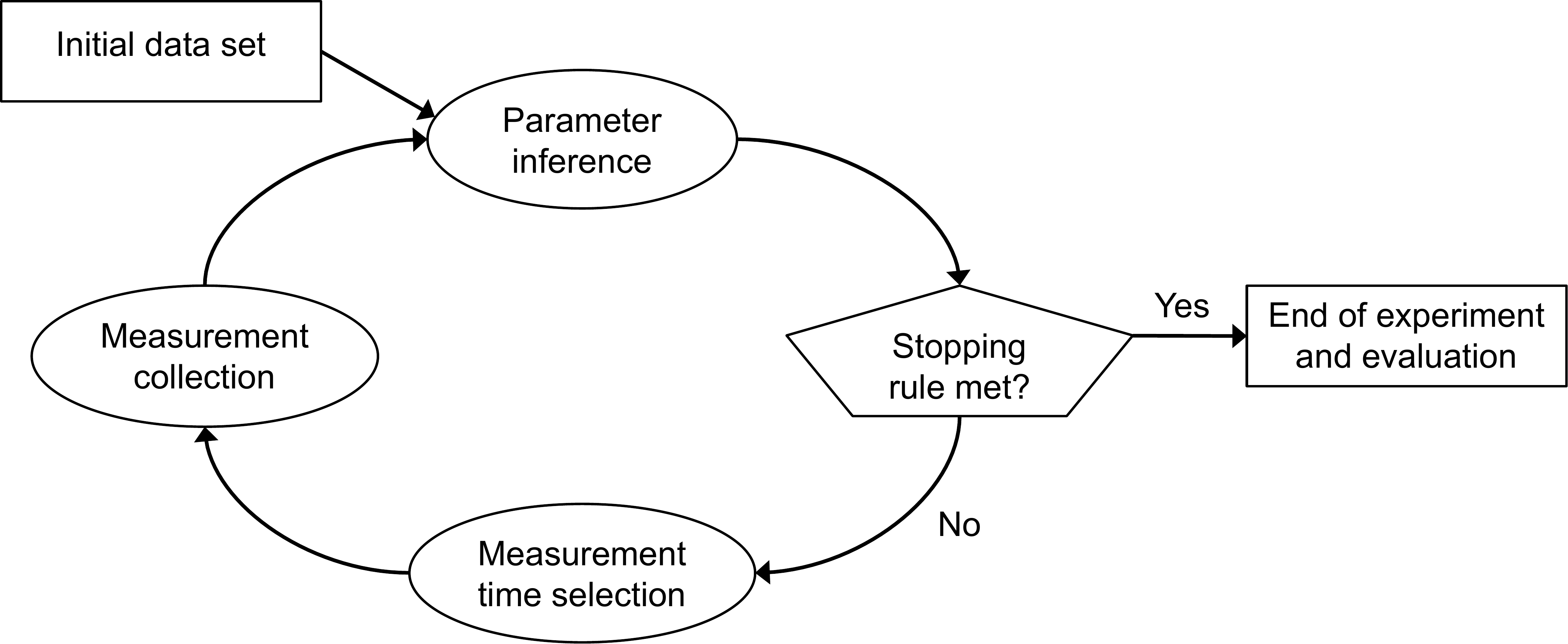}
	\caption{Schematic workflow of the proposed sequential experimental design: Based on an initial data set, initial parameter values are inferred. If a stopping rule is not yet satisfied, an experimental design optimisation identifies measurement times at which additional measurements are collected in a subsequent experiment. For the enlarged data set, parameters are re-inferred. The cycle of design optimisation, collecting new measurements and parameter inference is repeated until the stopping rule is satisfied or a maximum number of sequential steps is reached. Adapted from \cite{Terejanu2012}.}
    \label{Figure_1}
\end{figure}

Let $[T_1,T_2]$ be the experimental time window, where $0\le T_1<T_2<\infty$. We discretise the time window by a candidate grid $\bm \tau=\{\tau_1,\dots,\tau_G\}$, satisfying $T_1=\tau_1<\dots<\tau_G=T_2$. The grid points represent candidate time points at which measurements may be taken. We propose a sequential experimental procedure, selecting measurement times over multiple design steps and sequentially collecting additional measurements which immediately enter the next iteration of design optimisation. To start with, we assume that an initial data set is available, providing initial parameter estimates needed for the first optimisation step. Based on that, our sequential design procedure cycles through four steps, illustrated in Figure~\ref{Figure_1}: checking whether a stopping criterion is met, proposing new measurement times, collecting additional measurements, and updating parameter estimates. This cycle is repeated for at most $S\in\mathbb{N}$ times, with early termination governed by the stopping rule. We focus on two components of this cycle: selecting measurement times (Section~\ref{sec:design_approaches}) and proposing the stopping rule (Section~\ref{sec:evaluation_stopping}). We take the measurement collection and the parameter inference method as given. 

\subsection{Design approaches for measurement time proposals }\label{sec:design_approaches}

At each stage of the sequential design procedure, let~$\bm y_{\mathrm{obs}}$ denote the currently available data, $\bm t_{\mathrm{obs}}$ the corresponding measurement times, and~$\hat{\bm{\theta}}$ the associated vector of parameter estimates. Often, only a subset of the model parameters are relevant for design optimisation. Let $\mathcal{D}\subseteq\{1,\dots,p\}$ denote the index set of these parameters of interest, with $p_{\mathcal{D}}=|\mathcal{D}|$. With $\mathcal{D}=\{d_1,\dots,d_{p_{\mathcal{D}}}\}$, where $d_1<\dots<d_{p_{\mathcal{D}}}$, we write $\bm\theta_{\mathcal{D}}=(\theta_{d_1},\dots,\theta_{d_{p_{\mathcal{D}}}})^{\mathrm T}$ for the corresponding subvector of~$\bm\theta$. Within this work, the noise scale parameter~$\sigma$ is treated as nuisance parameter and is not included among the parameters of interest in the design optimisation, as is common in optimal experimental design \citep{Bock2013,Litwin2022,Qi2026}. However, the precision of its estimate can affect subsequent inference \citep{Gilmour2012}. At each step of the sequential design procedure, we fix its value at its maximum likelihood estimate obtained from the available data, i.\,e.\ $\sigma=\hat{\sigma}$.

\subsubsection{D-optimal design}

A D-optimal design maximises the determinant of the FIM and thus the information the data provides about the parameters. Since the inverse of the FIM approximates the variance–covariance matrix of the parameter estimates, maximising the FIM determinant corresponds to minimising the volume of their joint confidence ellipsoid, a common summary measure of the overall parameter uncertainty \citep{Bauer2000}. In our sequential design procedure, the optimisation problem therefore reads
\begin{align}\label{design:optimisation_constrained}
    \underset{t\in[T_1,T_2]}{\arg\max}~\det\left[\bm{\mathcal{I}}(\hat{\bm{\theta}};\bm t_{\mathrm{obs}})+\bm{\mathcal{I}}(\hat{\bm{\theta}};t)\right],
\end{align}
where the matrix $\bm{\mathcal{I}}(\hat{\bm{\theta}};\bm t_{\mathrm{obs}})$ reflects the information associated with the already available observations~$\bm y_{\mathrm{obs}}$, while the matrix $\bm{\mathcal{I}}(\hat{\bm{\theta}}; t)$ indicates the information that an additional measurement of~$Y$ at time~$t$ would contribute \citep{Bauer2000, Koerkel2002, Kutalik2004}. To remove the boundary constraints $t\in[T_1,T_2]$ from the optimisation problem~\eqref{design:optimisation_constrained}, we apply a logit transformation to~$t$, such that 
\begin{align}\label{design:inverse_logit}
    \tilde t=\log\left(\frac{t-T_1}{T_2-t}\right), \quad\text{with}\quad
    t=T_1+\frac{T_2-T_1}{1+\mathrm{e}^{-\tilde t}}\,.
\end{align}
The D-optimal design is numerically sensitive to the magnitudes of the model parameters. To balance the parameters' impact on the design optimisation, we scale the FIM with a diagonal matrix $\bm S=\mathrm{diag}(\hat\theta_{d_1},\dots,\hat\theta_{d_{p_{\mathcal{D}}}})$ \citep{Koerkel2002}. The transformation and the scaling lead to the unconstrained optimisation problem
\begin{align}\label{design:optimisation_unconstrained}
    \underset{\tilde t\in\mathbb{R}}{\arg\max}~\log\left(\det\left[\bm S\cdot\left(\bm{\mathcal{I}}(\hat{\bm{\theta}};\bm t_{\mathrm{obs}})+\tilde{\bm{\mathcal{I}}}(\hat{\bm{\theta}};\tilde t)\right)\cdot \bm S\right]\right),
\end{align}
where we additionally take the logarithm of the determinant to facilitate numerical optimisation without changing the location of the optimum, and $\tilde{\bm{\mathcal{I}}}(\hat{\bm{\theta}};\tilde t)={\bm{\mathcal{I}}}(\hat{\bm{\theta}}; t)$. The result of this optimisation and subsequent back-transformation yield a new measurement time proposal~$t^*\in(T_1,T_2)$. 

If only a subset of the model parameters is of interest, while the remaining parameters other than~$\sigma$ are treated as nuisance parameters, one may consider the so-called $D_S$-optimal design \citep{Atkinson2007}. In this case, we divide the information given by the full FIM by the information related to the nuisance parameters for the design optimisation which are not contained in~$\bm\theta_{\mathcal{D}}$. Formula~\eqref{design:optimisation_unconstrained} then changes to 
\begin{align}\label{design:ds_optimisation_unconstrained}
\underset{\tilde t\in\mathbb{R}}{\arg\max}~\log\left(\frac{\det\left[\bm S\cdot\left(\bm{\mathcal{I}}(\hat{\bm{\theta}};\bm t_{\mathrm{obs}})+\tilde{\bm{\mathcal{I}}}(\hat{\bm{\theta}};\tilde t)\right)\cdot\bm S\right]}{\det\left[\bm S_2\cdot\left(\bm{\mathcal{I}}_2(\hat{\bm{\theta}};\bm t_{\mathrm{obs}})+\tilde{\bm{\mathcal{I}}}_2(\hat{\bm{\theta}};\tilde t)\right)\cdot\bm S_2\right]}\right),
\end{align}
where the matrices~$\bm{\mathcal{I}}_2$, $\tilde{\bm{\mathcal{I}}}_2$, and~$\bm S_2$ are submatrices of~$\bm{\mathcal{I}}$, $\tilde{\bm{\mathcal{I}}}$, and~$\bm S$, respectively, corresponding to the nuisance parameters.

When aiming to propose $n_{\mathrm{opt}}>1$ rather than only one additional measurement time simultaneously, the optimised time points are collected in the vector $\tilde{\bm t}=(\tilde t_1,\dots,\tilde t_{n_{\mathrm{opt}}})^{\mathrm{T}}$, and the optimisation problems~\eqref{design:optimisation_unconstrained} and~\eqref{design:ds_optimisation_unconstrained} become $n_{\mathrm{opt}}$-dimensional. For the FIMs~$\bm{\mathcal{I}}$ and~$\tilde{\bm{\mathcal{I}}}$ appearing in~\eqref{design:optimisation_unconstrained} and~\eqref{design:ds_optimisation_unconstrained}, each additional measurement time contributes one additional row to the Jacobian matrix defined in Equation~\eqref{basics:jacobian}. To ensure that the proposed measurement times are ordered, we extend the logit transformation in Equation~\eqref{design:inverse_logit} recursively. We set
\begin{align}\label{design:multi_dim_inverse_logit}
    \tilde t_1=\log\left(\frac{t_1-T_1}{T_2-t_1}\right),\quad\text{and}\quad
    \tilde t_i=\log\left(\frac{t_i-t_{i-1}}{T_2-t_i}\right),~i=2,\dots,n_{\mathrm{opt}},
\end{align}
and the corresponding inverse logit-transformations are given by
\begin{align*}
    t_1=T_1+\frac{T_2-T_1}{1+\mathrm{e}^{-\tilde t_1}},\quad\text{and}\quad
    t_i=t_{i-1}+\frac{T_2-t_{i-1}}{1+\mathrm{e}^{-\tilde t_i}},~i=2,\dots,n_{\mathrm{opt}}.
\end{align*}
This transformation guarantees that the measurement times $\bm t^*=(t_1^*,\dots,t_{n_{\mathrm{opt}}}^*)^{\mathrm{T}}$ corresponding to an optimised solution~$\tilde{\bm t}^*$ satisfy $T_1<t_1^*<\dots<t_{n_{\mathrm{opt}}}^*<T_2$. The resulting ordering avoids multiple equivalent representations of the same design arising from permutations of the measurement times. In the application presented in Section~\ref{sec:application}, we employ multi-start optimisation to obtain~$\tilde{\bm t}^*$. We generate candidate measurement times in $[T_1,T_2]$ using an adjusted Latin hypercube sampling scheme. Within each sample, the measurement times are sorted in increasing order and subsequently transformed to unconstrained starting values for $\tilde{\bm t}$ using the transformations given in Equations~\eqref{design:multi_dim_inverse_logit}.

As outlined in Section~\ref{sec:intro}, FIM-based methods may produce locally optimal but globally suboptimal designs for nonlinear models, particularly when small-sample uncertainty is poorly captured by the inverse FIM. For that reason, we propose two further designs.

\subsubsection{Profile likelihood-based design}\label{sec:design_pl}

Our next approach is based on model predictions obtained through PL-based confidence intervals and related to the approach proposed by \cite{Steiert2012}. We consider a finite representative subset of the confidence interval $\mathrm{CI}\left(\theta_{d_j};\Delta_{\alpha}^{\mathrm{Cant}}\right)$ for each parameter~$\theta_{d_j}$ of interest contained in~$\bm\theta_{\mathcal{D}}$. For each point~$q$ of such a subset, the remaining components~$\theta_{l}$ of~$\bm\theta$, $l\neq d_j$, have been estimated within the PL computation conditional on $\theta_{d_j}=q$ (cf.\ Equation~\ref{basics:profile}). We denote the resulting vector of parameter values by~$\hat{\bm\theta}(\theta_{d_j}=q)$, in which $\theta_{d_j}=q$ is set. We simulate trajectories of the observable 
\begin{align*}
    \eta_{d_j,q}(t)=h\left(\bm x(t), \hat{\bm\theta}(\theta_{d_j}=q)\right)
\end{align*}
for each~$\theta_{d_j}$ of~$\bm\theta_{\mathcal{D}}$ and all corresponding values~$q$ from the finite subsets of the respective confidence intervals. The range of predicted values reflects the prediction uncertainty induced by the parameter uncertainty based on the underlying data set. The PL-based approach selects the time point $t^*\in\{\tau_1,\dots,\tau_G\}$ as additional measurement time at which the prediction uncertainty is largest.

\begin{figure}
	\centering
	\includegraphics[width=\textwidth]{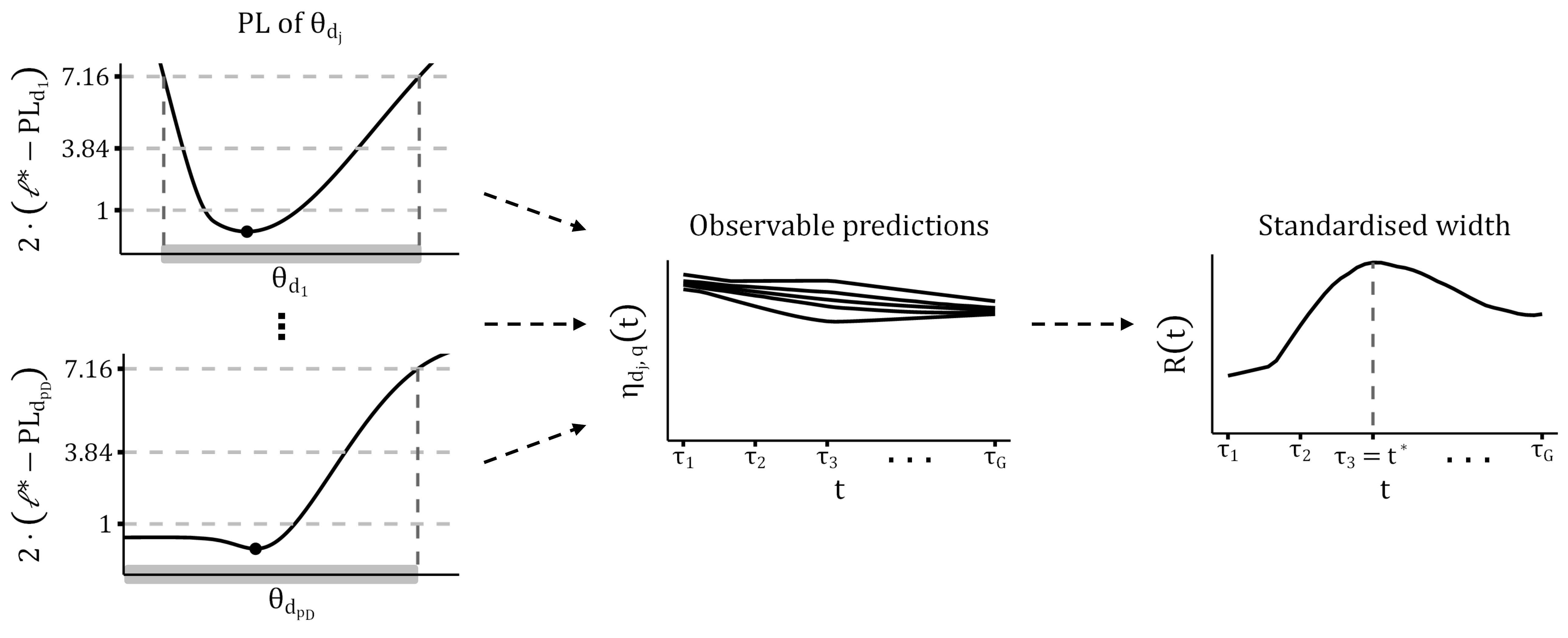}
	\caption{PL-based approach for proposing an additional measurement time. Left: PLs (black lines) with PL-based confidence intervals $\mathrm{CI}(\theta_{d_j};\Delta_{0.05}^{\mathrm{Cant}})$ (grey shaded areas on the horizontal axes) for the parameters of interest $\theta_{d_j}$, $j=1,\dots,p_{\mathcal{D}}$. The vertical axes are transformed by $2\cdot\left(\ell^*-\mathrm{PL}_j(q)\right)$ with $\ell^*=\ell(\hat{\bm\theta}|\bm y)$. Middle: predicted trajectories of the observable~$\eta_{d_j,q}$ obtained from parameter vectors corresponding to the confidence intervals on the left. Right: the standardised width of the range of predicted trajectories $R(t)$. The candidate time~$\tau_g$, $g=1,\dots,G$, with the largest width is proposed as additional measurement time~$t^*$.}
    \label{Figure_2}
\end{figure}

To determine the measurement time~$t^*$, we extract the simulated values of the observable~$h$ at each candidate grid point~$\tau_g$. We compute a score representing the standardised width of the range of predicted trajectories at~$\tau_g$, formally defined by 
\begin{align*}
    R(\tau_g)=
    \frac{\max_{d_j,q} \eta_{d_j,q}(\tau_g) - \min_{d_j,q} \eta_{d_j,q}(\tau_g)}
    {\bar{\eta}(\tau_g)}\,.
\end{align*}
The numerator of $R(\tau_g)$ is the maximum width of the simulated observable~$h$ at~$\tau_g$, whereas the denominator normalises this width by the corresponding mean simulated observable value. In \cite{Steiert2012}, designs with a large range of predicted trajectories are regarded as meaningful. We therefore select the candidate grid point with the largest score as the next measurement time, i.\,e.\
\begin{align*}
    t^*=\underset{\tau\in\{\tau_1,\dots,\tau_G\}}{\arg\max}~R(\tau).
\end{align*}
The scheme is illustrated in Figure~\ref{Figure_2}.

When we aim to allocate $n_{\mathrm{opt}}>1$ measurement times within one sequential design step, we use a simulation-based extension of the procedure described above. After selecting the first measurement time~$t_1^*$, we construct a discrete grid of plausible observation values at~$t_1^*$ for the observable~$h$. The grid covers the range of simulated trajectory values at~$t_1^*$, extended by $z_{1-\alpha/2}\cdot\hat{\sigma}$ on either side to account for measurement noise, where $z_{1-\alpha/2}$ denotes the $(1-\alpha/2)$-quantile of the standard normal distribution, and where~$\hat{\sigma}$ is the estimated noise scale parameter. We subsequently generate $B\in\mathbb{N}$ hypothetical enlarged data sets by augmenting the currently available data with one hypothetical observation for the observable~$h$ at~$t_1^*$. For the $b$th hypothetical enlarged data set, $b=1,\dots,B$, we repeat the PL-based analysis and compute the score $R^{(b)}(\tau_g)$ at each candidate grid point~$\tau_g$. The average score is given by
\begin{align*}
    \bar{R}(\tau_g)=\frac{1}{B}\sum_{b=1}^B R^{(b)}(\tau_g)\,.
\end{align*}
The candidate grid point with the largest average score is selected as the second measurement time~$t_2^*$. If $n_{\mathrm{opt}}>2$, we apply the procedure iteratively. For the selection of~$t_i^*$, $i=3,\dots,n_{\mathrm{opt}}$, the hypothetical data sets are further augmented with plausible observations at~$t_{i-1}^*$. To avoid evaluating all combinations, the plausible observations are randomly assigned to the~$B$ data sets. The widths of the range of predicted trajectories and the resulting score are re-computed for the enlarged data sets, and the candidate grid point with the largest average score is selected as~$t_i^*$.

We outline an extension of the PL-based approach to a vector-valued observable~$\bm h$ in Appendix~\ref{sec:design_pl_extension}.

\subsubsection{Validation profile likelihood-based design}\label{sec:design_vpl}

The PL-based approach investigates how uncertainty in the model parameters translates into uncertainty in model predictions. Conversely, VPLs quantify how a new measurement may affect parameter uncertainty \citep{Kreutz2012,Litwin2022}. To this end, we assume that a measurement~$z$ of the observable~$h$ at time point~$t\in[T_1,T_2]$ is a realisation of the random variable $Y(t)$ from Equation~\eqref{basics:observable_error}. The VPL at time point~$t$ is given by
\begin{align*}
    \mathrm{VPL}(z|\bm{y}_{\mathrm{obs}})=\max_{\bm\theta}\ell\left(\bm\theta\left|z,\bm y_{\mathrm{obs}}\right.\right),\quad z\in\mathbb{R},
\end{align*}
where $\ell\left(\bm\theta\left|z,\bm y_{\mathrm{obs}}\right.\right)$ denotes the log-likelihood of the hypothetical data set obtained by augmenting~$\bm y_{\mathrm{obs}}$ with the observation~$z$ at time~$t$. Let $\hat z(t)=h(\bm x(t),\hat{\bm\theta})$ denote the prediction of observable~$h$ based on the parameter estimate $\hat{\bm\theta}$ which results from optimisation of~$\ell(\bm\theta|\bm y_{\mathrm{obs}})$. 

A validation confidence interval at level $1-\alpha$ and time point~$t$ is defined by 
\begin{align*}
	\mathrm{VCI}_{t,1-\alpha}\left(\bm y_{\mathrm{obs}}\right)
    =\left\{z\left|
    2\cdot\left(
    \ell\left(\left.\hat{\bm\theta}\right|\hat z(t),\bm y_{\mathrm{obs}}\right) -
    \mathrm{VPL}(z|\bm y_{\mathrm{obs}})\right) 
    \le\Delta_{\alpha}^{\chi_1^2}\right.\right\},
\end{align*}
where $\Delta_{\alpha}^{\chi_1^2}$ again denotes the $(1-\alpha)$-quantile of the $\chi_1^2$-distribution.

\begin{figure}
	\centering
	\includegraphics[width=0.8\textwidth]{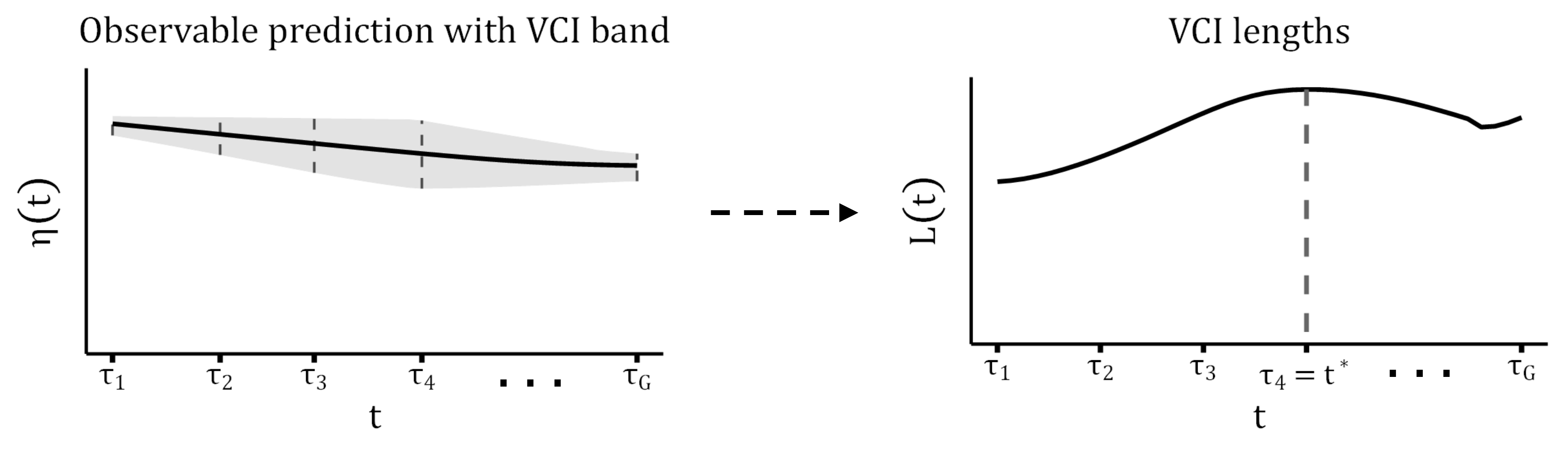}
	\caption{VPL-based approach for proposing an additional measurement time. Left: the predicted trajectory $\eta(t)=h(\bm{x}(t),\hat{\bm{\theta}})$ (black line) and the validation confidence intervals $\mathrm{VCI}_{t,1-\alpha}(\bm{y}_{\mathrm{obs}})$ (grey band) computed on a grid of candidate time points~$\tau_g$, $g=1,\dots,G$. Right: the candidate time~$\tau_g$ with the largest validation confidence interval is selected as the additional measurement time~$t^*$.}
    \label{Figure_3}
\end{figure}

For the experimental design approach, we compute validation confidence intervals for each candidate grid point~$\tau_g$. The corresponding score for a point~$\tau_g$ is defined by the validation confidence interval length
\begin{align*}
    L(\tau_g)=\mathrm{length}\left(\mathrm{VCI}_{\tau_g,1-\alpha}\left(\bm y_{\mathrm{obs}}\right)\right),
\end{align*}
defined as the difference between the maximum and minimum value of the validation confidence interval. Since a large validation confidence interval indicates that the prediction at the respective time point is poorly constrained by the available data \citep{Kreutz2012}, the candidate grid point with the largest score is again selected as the next measurement time, i.\,e.\
\begin{align*}
    t^*=\underset{\tau\in\{\tau_1,\dots,\tau_G\}}{\arg\max}~L(\tau).
\end{align*}
This design approach is visualised in Figure~\ref{Figure_3}.

If $n_{\mathrm{opt}}>1$, we select additional measurement times iteratively within the current step of the overall sequential design procedure, analogously to the PL-based approach described in Section~\ref{sec:design_pl}. For the selection of~$t_i^*$, $i=2,\dots,n_{\mathrm{opt}}$, we construct a discrete grid of plausible observations for the observable~$h$ at the previously selected time point~$t_{i-1}^*$. In contrast to the PL-based approach, this grid is based on the corresponding range of the validation confidence interval rather than on the range of simulated trajectories. The grid values are used to generate hypothetical enlarged data sets, and the validation confidence interval-based score is averaged over these data sets to select the next measurement time.

We propose an extension of the VPL-based approach to a vector-valued observable~$\bm h$ in Appendix~\ref{sec:design_vpl_extension}.

\subsection{Experimental evaluation and early stopping}\label{sec:evaluation_stopping}

For the experiment at hand, we consider an application in which the goal is to learn about the kinetics of the observed process, formalised as a hypothesis test on a model parameter. Thus, data is collected with the aim to test the corresponding statistical hypothesis. Specifically, we are interested in determining whether a component~$\theta_{\mathrm{eval}}$  of the parameter vector~$\bm\theta$ exceeds a pre-specified threshold~$\gamma$. This objective corresponds to the hypotheses $H_0:\theta_{\mathrm{eval}}\leq\gamma$ against $H_1:\theta_{\mathrm{eval}}>\gamma$. If~$H_0$ is rejected, we conclude that the data provides evidence that $\theta_{\mathrm{eval}}>\gamma$. 

In line with our overarching goal of promoting the efficient use of experimental resources, our sequential design includes regular assessments of whether further data collection is still meaningful. Thus, if the data collected so far provides sufficiently strong evidence against the null hypothesis to remain significant even after correction for multiple testing, despite the smaller sample size at this stage, the sequence of experiments can be terminated early. We formulate corresponding stopping rules here. To avoid unintended directional bias, the following construction utilises thresholds designed for that purpose.

In detail, we consider a pre-defined maximum number of~$S$ sequential steps, meaning at most $S+1$ planned analyses of the experimental goal: one for the initial data ($s=0)$ and one within each sequential step ($s=1,\dots,S)$. To assess the experimental goal for~$s=0,\dots,S$, we construct PL-based confidence intervals $\mathrm{CI}_s\left(\theta_{\mathrm{eval}};\Delta_{\alpha_{\mathrm{Poc}(S+1)}}^{\mathrm{Cant}}\right)$ of~$\theta_{\mathrm{eval}}$, always using the data collected until and including step~$s$. We choose a threshold~$\Delta_{\alpha_{\mathrm{Poc}(S+1)}}^{\mathrm{Cant}}$ that is obtained through applying the Cantelli-based adjustment \citep{Toensing2023} to the nominal significance level applied at each analysis of a classical two-sided Pocock design \citep{Jennison2025} to account for multiple testing. The resulting threshold depends on the maximum number of sequential steps~$S$ but is constant across all $S+1$ planned analyses. Its construction is provided in Appendix~\ref{app:ci_cantelli_pocock}. The nominal overall type~I error level of the classical Pocock design, however, does not automatically carry over to the adapted rule.

Formally, we reject~$H_0$ at an analysis $s=0,\dots,S$ if the confidence interval of~$\theta_{\mathrm{eval}}$ lies entirely above~$\gamma$, that is, if
\begin{align}\label{design:evaluation_rule}
    \mathrm{CI}_s\left(\theta_{\mathrm{eval}};\Delta_{\alpha_{\mathrm{Poc}(S+1)}}^{\mathrm{Cant}}\right)\subset(\gamma,\infty).
\end{align}
If~$H_0$ is rejected at an analysis with $s<S$, the experiment stops early. Otherwise, if $s<S$, the experiment proceeds to the next sequential design step (cf.\ Figure~\ref{Figure_1}). The rule from~\eqref{design:evaluation_rule} can thus be regarded as a stopping rule for early termination of a sequential experiment when enough evidence has been collected for rejecting the~$H_0$ hypothesis. At the final analysis ($s=S$), we apply the same rule, and the experiment ends regardless of the outcome.

\section{Simulation study}\label{sec:application}

The previous section introduced three model-based experimental design approaches to optimising the selection of measurement times and examined them from a theoretical perspective. We now assess their practical applicability and performance against each other and also against two heuristic strategies. To that end, we conduct a simulation study which is derived from a real-world application example but conducted with entirely synthetic data. This allows us to work with a known ground truth against which to evaluate the results of the optimisation procedure.

In particular, the study builds on the mathematical framework for preclinical experiments on acute leukaemia presented by \cite{Waesche2026}. These experiments aim to identify therapeutic targets by investigating whether gene knockouts inhibit leukaemia cell growth. Leukaemic patient-derived xenograft (PDX) cells with one gene knockout -- generated using CRISPR-Cas9, for example -- are engrafted into mice alongside an unmodified control population \citep{Bahrami2023,Ghalandary2023}. Before engraftment, the proportion of modified cells is measured. To determine the proportion once more at a later time, a mouse must be sacrificed so that cells can be extracted from its bone marrow. Therefore, each mouse provides one terminal output measurement. The input and output measurements are used to assess whether the modified population grows more slowly than the control population. Because measurements at different output times require different mice, proposing meaningful measurement times is particularly important for limiting animal use.

We perform all simulations and analyses in~\textsf{R} \citep[Version~4.5.0;][]{Rsoftware}. We use the packages \textsf{GillespieSSA} \citep[Version~0.6.2;][]{Pineda-Krch2022} for the tau-leaping method, \textsf{dMod} \citep[Version~1.0.2;][]{Kaschek2019} for parameter estimation and PL calculations, \textsf{numDeriv} \citep[Version~2016.8.1.1;][]{numDeriv} for numerical differentiation, and \textsf{lhs} \citep[Version~1.3.0;][]{lhs} for Latin hypercube sampling.

\subsection{Logistic growth model}

We describe the dynamics of the modified and control cell populations by a two-dimensional logistic growth model
\begin{align}\label{application:ode}
\begin{split}
    \frac{\mathrm{d}x_1(t)}{\mathrm{d}t}
    &=\lambda_1\left(1-\frac{x_1(t)+x_2(t)}{K}\right)x_1(t),\\
    \frac{\mathrm{d}x_2(t)}{\mathrm{d}t}
    &=\lambda_2\left(1-\frac{x_1(t)+x_2(t)}{K}\right)x_2(t),
\end{split}
\end{align}
where~$x_1$ and~$x_2$ denote the numbers of modified and control cells, respectively. The populations share a carrying capacity $K>0$ and have positive mouse-specific initial values $x_1(0),x_2(0)\in\mathbb{N}$. For the growth rates, we allow $\lambda_1\in\mathbb{R}$ to account for a possible decline of the modified population, whereas we assume unimpeded growth for the control population, that is, $\lambda_2>0$. We model the observed proportion of modified cells at time~$t$ by
\begin{align}\label{application:observable}
	Y(t)
    =\frac{x_1(t)}{x_1(t)+x_2(t)}+\varepsilon(t),\quad t\ge0,
\end{align}
where $\varepsilon\sim\mathcal{N}(0,\sigma^2)$ and $\sigma>0$. To make this model structurally identifiable, we fix the mouse-specific initial conditions~$x_1(0)$ and we additionally fix the carrying capacity~$K$ to facilitate parameter estimation. 
We consider the growth rate difference $\delta=\lambda_2-\lambda_1$ to assess whether the gene knockout inhibits the growth of the modified population relative to the control. We reparametrise Equation~\eqref{application:ode} by substituting $\lambda_2=\lambda_1+\delta$ to directly infer~$\delta$. We represent the remaining positive parameters that are estimated, such as~$\sigma$ and the mouse-specific initial conditions~$x_2(0)$, on a logarithmic scale. For parameter estimation and PL computation, we add an $L_2$-penalty on the parameters to the objective functions to ensure that the applied trust region optimiser avoids extreme parameter estimates for a non-identifiable model. We remove this constraint to derive PL-based confidence intervals \citep{Kaschek2019,Waesche2026}.

\subsection{Sequential experimental design framework}

We simulate the cell population dynamics~$\bm x(t)$ in each mouse using the optimised tau-leaping method \citep{Cao2006}, an approximate version of Gillespie's stochastic simulation algorithm \citep{Gillespie1976,Gillespie1977}. Following \cite{Waesche2026}, proliferation in Population~$i$, $i=1,2$, occurs with propensity $b_i\cdot x_i$, while death occurs with propensity $(d_i+(b_i-d_i)\cdot(x_1+x_2)/K)\cdot x_i$ at any time~$t$. A deterministic approximation of these stochastic dynamics equals the two-dimensional logistic growth model from Equation~\eqref{application:ode} \citep{Wilkinson2019}. We generate observations by adding normally distributed measurement error to the simulated proportions of modified cells, as described in Equation~\eqref{application:observable}, and restrict the resulting observations to $[0,1]$. Table~\ref{Table_1} lists the parameter values used to simulate data from a ground truth with no, a weak, and a strong knockout effect. A gene knockout may increase the death rate~$d_1$ of the modified cell population: $d_1$ is unchanged in the no-effect scenario and increased in the weak- and strong-effect scenarios \citep{Waesche2026}.

\begin{table}
\centering
    \caption{
    Parameter values used for Gillespie's algorithm to simulate observations from fictitious mice under three knockout effect scenarios.}
	\begin{tabular}{lcccccccc}
		\toprule
        & \multicolumn{8}{c}{Parameters for Gillespie's algorithm} \\
        \cmidrule(lr){2-9}
		Knockout effect & $b_1$ & $d_1$ & $b_2$ & $d_2$ & $K$ & $x_1(0)$ & $x_2(0)$ & $\sigma$  \\ 
		\midrule
        None & $0.5$ & $0.1$ & $0.5$ & $0.1$ & $10^9$ & $5\cdot10^4$ & $5\cdot10^4$ & $0.02$ \\	
        Weak & $0.5$ & $0.11$ & $0.5$ & $0.1$ & $10^9$ & $5\cdot10^4$ & $5\cdot10^4$ & $0.02$ \\	
		Strong & $0.5$ & $0.2$ & $0.5$ & $0.1$ & $10^9$ & $5\cdot10^4$ & $5\cdot10^4$ & $0.02$ \\	
        \bottomrule
	\end{tabular}
    \label{Table_1}
\end{table}

The knockout experiments typically last between~$1$ and~$2.5$ months. We therefore consider the experimental time window $[T_1,T_2]=[1,40]$, discretised by the daily grid $\bm{\tau}=(1,2,\dots,40)$ of candidates for output measurement times. At the start of a sequential design procedure, we assume that an initial data set comprising eight observations from four mice is available: Each mouse contributes one input measurement from~$t=0$. In addition, two of these mice provide terminal output measurements on day $t=14$, and the other two on day $t=40$. Up to six additional mice can be included within the whole sequential design procedure, yielding a maximum of~$20$ observations from ten mice. We investigate sequential schemes in which either one mouse or two mice are added per design step, that is, $n_{\mathrm{opt}}\in\{1,2\}$, yielding~$S=6$ and~$S=3$, respectively. For each of these additional mice, we assume that its input measurement from~$t=0$ is available before proposing its output measurement time. The design decision at a sequential step is therefore based on the~$n_{\mathrm{opt}}$ input measurements and all previously available observations. Throughout the study, time is measured relative to the engraftment of each mouse, with $t=0$ denoting its input measurement. Thus, a measurement at $t=14$ is taken~$14$ days after that mouse's engraftment. The corresponding calendar dates may differ between mice and sequential design steps. Overall, we simulate~$100$ sequential experiments for each combination of knockout effect scenario and value of~$S$. If a design optimisation fails for numerical reasons within the simulation of a sequential experiment, we will terminate the attempt and restart the simulation. 

In our application, the experimental objective is to detect a growth-inhibiting effect of a gene knockout. At each step $s=0,\dots,S$, we assess a possible growth-inhibiting effect based on a confidence interval $\mathrm{CI}_s\left(\delta;\Delta_{\alpha_{\mathrm{Poc}(S+1)}}^{\mathrm{Cant}}\right)$ for the growth rate difference~$\delta$, with Pocock boundaries for an overall type~I error of $0.05$. If the stopping rule~\eqref{design:evaluation_rule} is met at a step $s<S$, early termination of the experiment constitutes stopping for efficacy. In \cite{Waesche2026}, the authors additionally account for the case in which a PL-based confidence interval is a subset of the negative real line. Such a case indicates a growth-enhancing effect, which is biologically incomprehensible and, therefore, not considered as evidence for the experimental objective and for stopping here.

Within the design optimisation at each sequential step, we investigate three choices of parameters of interest for the D-optimal design and the PL-based approach to reduce parameter uncertainty, especially for~$\delta$. Each choice includes~$\delta$, our key parameter for assessing a potential growth-inhibiting effect. The first includes~$\lambda_1$, $\delta$, and the mouse-specific initial conditions~$x_2(0)$. The second includes~$\delta$ and the mouse-specific initial conditions~$x_2(0)$, while the third includes only~$\delta$.

The PL- and the VPL-based approaches select measurement times directly from the discrete candidate grid $\bm\tau$, whereas the D-optimal design yields continuous solutions. To compare the approaches on the same set of candidate output times, we map each solution of the D-optimal design~$t_i^*$, $i=1,\dots,n_{\text{opt}}$, to its nearest point on~$\bm\tau$. 

In addition to the three model-derived design optimisation approaches, we explore the performance of two trivial, heuristic strategies: The first strategy selects day~$40$ as the output measurement time for each additional mouse, reflecting the practice of taking late measurements at an advanced stage of leukaemia. We refer to it as `late sampling' in the following. The second one allocates the six additional output measurement times evenly across the candidate grid and is thus called `even sampling'.

\subsection{Results}

In the following, we report the empirical findings from the simulation study: We start with a description of numerical failures encountered during the simulations. Next, we compare the design approaches in terms of the allocation of the output measurement times, the reduction of parameter uncertainty, and the detection of growth-inhibiting effects. The results are broadly similar for $S=3$ and $S=6$. We therefore focus on the results for $S=6$ in this section. The corresponding figures for $S=3$ are presented in Appendix~\ref{app:results_s3}.

\subsubsection{Numerical failures}

In practice, the proposed design optimisation may fail for numerical reasons. Table~\ref{Table_2} summarises the number of such cases by design approach and knockout effect scenario. No failures were observed in the strong-effect scenario for either value of~$S$, and none of the PL-based variants required a restart in any scenario. In the weak- and no-effect scenarios, the computation of the D-optimal design sometimes failed to converge, and the VPL-based approach sometimes yielded unbounded validation confidence intervals.

\begin{table}
    \centering
    \caption{Numbers of simulation attempts (out of 100 each) restarted due to numerical failures for $S=6$ by design approach and knockout effect scenario. Counts are summed over the variants of the PL-approach and the D-optimal design.}
    \begin{tabular}{clccc}
        \toprule
        & & \multicolumn{3}{c}{Design approach} \\
        \cmidrule(lr){3-5}
        $S$ & Knockout effect & D-optimal & PL-based  & VPL-based  \\
        \midrule
        6 & None     &  7 &  0 & 2 \\
        6 & Weak   &  4 & 0 & 0 \\
        6 & Strong &  0 &  0 &  0 \\
        \bottomrule
    \end{tabular}
    \label{Table_2}
\end{table}

In the no-effect scenario, the failures are likely to be related to the structural non-identifiability of~$\lambda_1$. In this case, the full FIM is singular. A singular matrix has a determinant of zero and cannot yield a finite log-determinant if used directly in the D-criterion. Limited information about the model parameters due to the structural non-identifiability may also contribute to unbounded validation confidence intervals in the VPL-based approach (cf.\ \cite{Litwin2022}). Although~$\lambda_1$ is structurally non-identifiable, individual simulation runs may still yield a non-singular FIM at the estimated parameter values and bounded validation confidence intervals. Due to the stochastic nature of Gillespie's algorithm and the measurement error, generated data may deviate from the no-effect assumption such that these two design approaches, especially the D-optimal design, is applicable. In the weak-effect scenario, $\lambda_1$ is structurally identifiable. As shown later in Section~\ref{sec:results_uncertainty}, however, its confidence intervals are frequently unbounded, indicating poor practical identifiability.

\subsubsection{Allocation of proposed output measurement times}

\begin{figure}
	\centering
	\includegraphics[width=\textwidth]{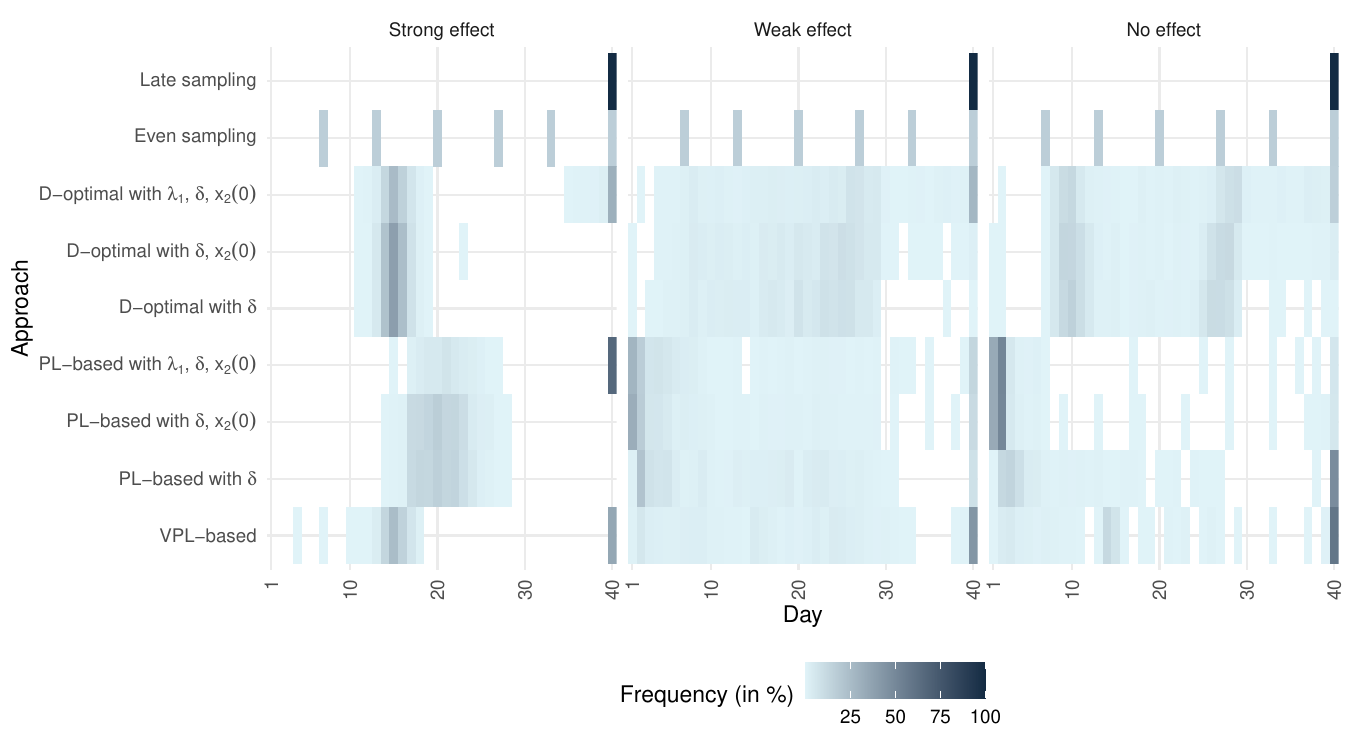}
	\caption{Relative frequencies of the allocated output measurement days for $S=6$ by design approach and underlying knockout effect scenario.}
    \label{Figure_4}
\end{figure}

The allocation of output measurement times per design approach and knockout effect (ground truth) scenario is shown in Figure~\ref{Figure_4}. By construction, the late sampling scheme assigns all six measurements to day~$40$, whereas the even sampling scheme distributes them over six evenly spaced days. For the model-based approaches, the allocation patterns vary across knockout effect scenarios. 

In the strong-effect scenario, the D-optimal and PL-based variants with $\bm\theta_{\mathcal{D}}=(\lambda_1,\delta,x_2(0))$ allocate some measurements near the end of the experimental time window, close to day~$40$. Most of their remaining time proposals fall between days~$10$ and~$20$ for the D-optimal variant and between days~$15$ and~$30$ for the PL-based variant. The VPL-based approach shows an allocation pattern similar to that of the D-optimal variant targeting all three parameters. When $\lambda_1$ is not among the parameters of interest~$\bm\theta_{\mathcal{D}}$, the D-optimal and PL-based variants concentrate all of their measurement proposals in the same respective ranges between days~$10$ and~$30$ but allocate no measurements near day~$40$. Thus, late measurements are more common when~$\lambda_1$ is included among the parameters of interest.

In the weak- and no-effect scenarios, the model-based approaches tend to distribute measurements more broadly across the experimental time window. The VPL-based approach and the D-optimal and PL-based variant with $\bm\theta_{\mathcal{D}}=(\lambda_1,\delta,x_2(0))$ still allocate some measurements close to day~$40$, particularly in the weak-effect scenario. The PL-based variants also allocate some measurements near day~$1$ in the weak-effect scenario, and this pattern is more pronounced in the no-effect scenario. This allocation is due to the fact that, when candidate times have the same objective value, our implementation selects the earliest of those times to avoid prolonging the experiment without a corresponding gain. In the no-effect scenario, the D-optimal variants concentrate their allocations around day~$10$ and between days~$25$ and~$30$.

\subsubsection{Reduction of parameter uncertainty}\label{sec:results_uncertainty}

\begin{figure}
	\centering
	\includegraphics[width=0.9\textwidth]{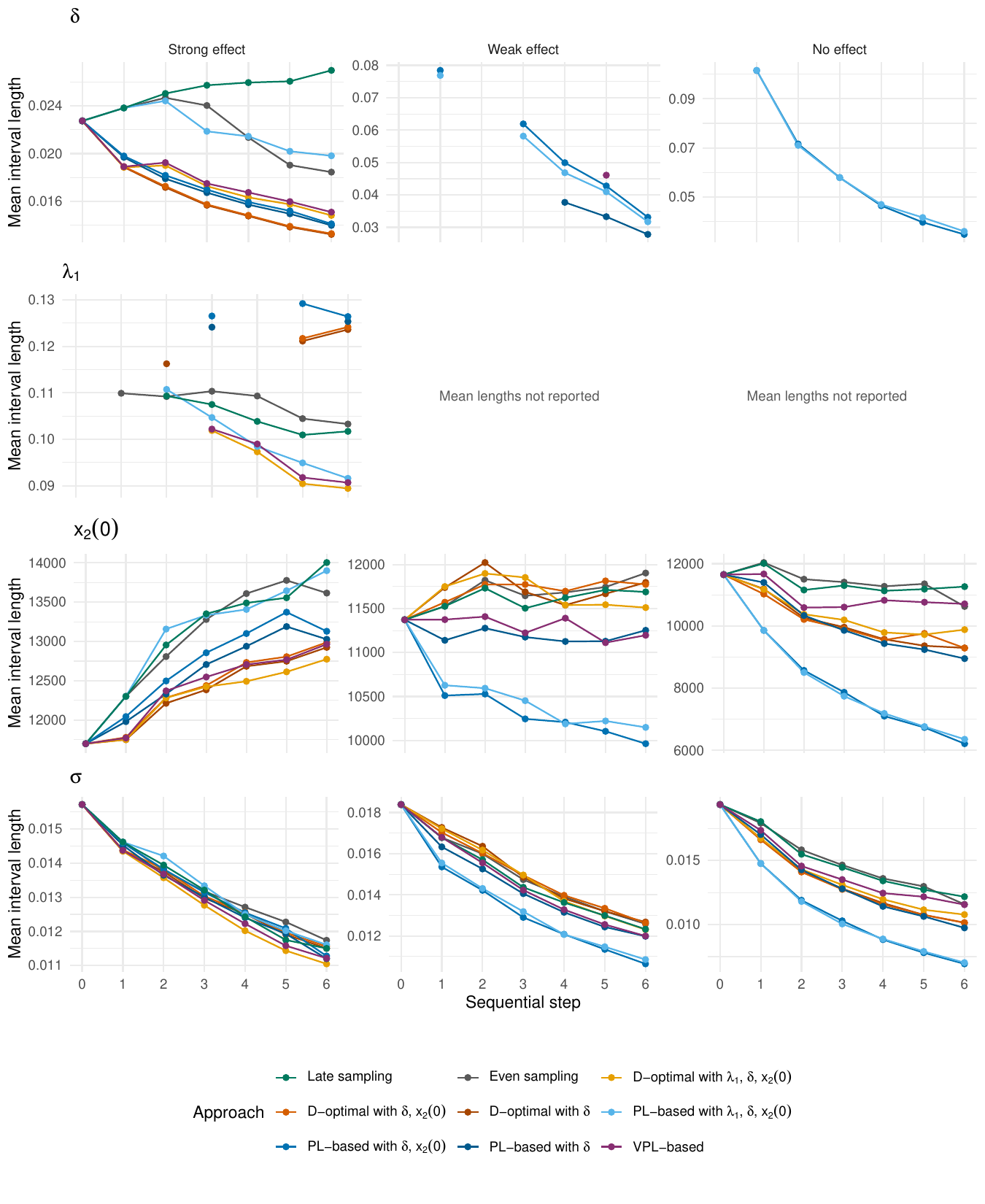}
	\caption{Mean of finite confidence interval lengths for~$\delta$, $\lambda_1$, $x_2(0)$, and~$\sigma$ by design approach and knockout effect scenario for $S=6$. Step~$0$ denotes the initial estimate. Means are omitted when more than five runs yield intervals of infinite length.}
    \label{Figure_5}
\end{figure}

We compute mean confidence interval lengths for the single parameters based on the initial data and after each sequential step. This way, we aim to compare the design approaches in terms of parameter uncertainty reduction (cf.\ \cite{Qi2026}). For each combination of effect scenario, sequential step, design approach, and parameter, we calculate the mean over the finite interval lengths. We omit the mean if more than five of the~$100$ simulated experiments yield an interval of infinite length. The resulting means therefore describe interval lengths among runs with finite intervals; the runs contributing to a mean can differ across steps. The results are shown in Figure~\ref{Figure_5}.

In the following, we focus on the growth parameters~$\delta$ and~$\lambda_1$, as these are most relevant to the evaluation of the experiments. For the mouse-specific initial conditions~$x_2(0)$, we first average the confidence interval lengths across mice within each data set and then average the resulting values across simulated data sets. The initial conditions and the error parameter~$\sigma$ are generally practically identifiable across design approaches, consistent with the findings of~\cite{Waesche2026}.

In the strong-effect scenario, most model-based approaches achieve similar reductions in uncertainty for~$\delta$. The two D-optimal variants that do not target~$\lambda_1$ yield the shortest mean intervals, whereas the PL-based variant targeting all three parameters yields the longest mean intervals among the model-based approaches. In contrast, at least one sequential step is needed for every approach before enough runs yield finite intervals for~$\lambda_1$ to report a mean. The VPL-based approach and the D-optimal and PL-based variants that include~$\lambda_1$ among the parameters of interest yield the shortest mean intervals. For the variants that exclude~$\lambda_1$, means cannot be reported at several steps and are comparatively large at the final two steps.

In the no-effect scenario, the underlying population growth rates~$\lambda_1$ and~$\lambda_2$ are equal. At this parameter configuration, parameter~$\lambda_1$ is structurally non-identifiable based on the observations given by Equation~\eqref{application:observable}. In the weak-effect scenario, $\lambda_1$ is structurally identifiable, but its confidence intervals are frequently unbounded, indicating poor practical identifiability. We therefore do not report mean interval lengths for $\lambda_1$ in either scenario. For~$\delta$, the PL-based variants with $\bm\theta_{\mathcal{D}}=(\lambda_1,\delta,x_2(0))$ and $\bm\theta_{\mathcal{D}}=(\delta,x_2(0))$ are the main approaches that yield enough finite intervals to report a mean in both scenarios after at least one sequential step. In the weak-effect scenario, the PL-based variant targeting $\delta$ reaches this point after measurements from at least four additional mice have been added. For most combinations of a PL-based variant and effect scenario, the mean length of the finite intervals decreases over the remaining steps once it can be reported.

\subsubsection{Effect detection frequencies}

\begin{figure}
	\centering
	\includegraphics[width=0.95\textwidth]{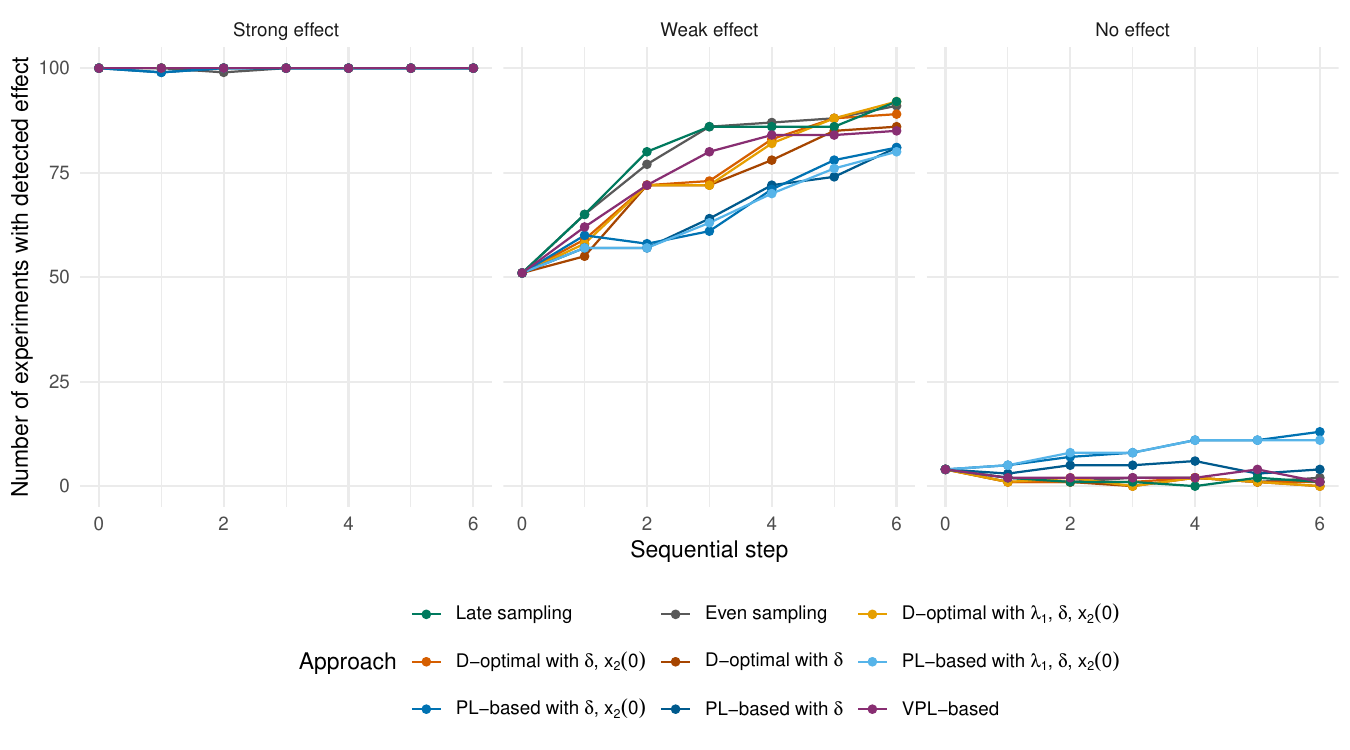}
	\caption{Number of simulated experiments meeting the effect detection rule at each planned analysis for $S=6$ by design approach and knockout effect scenario. Step~$0$ denotes the analysis of the initial data. Counts are reported for each sequential step rather than cumulatively.}
    \label{Figure_6}
\end{figure}

Figure~\ref{Figure_6} shows how often the stopping rule in Equation~\eqref{design:evaluation_rule} is met per sequential analysis $s=0,\dots,6$. Within the framework of the simulation study, we continue to add measurements at proposed time points even after having reached the stopping rule. The reported frequencies represent detection events at each sequential step rather than cumulative flags. In the strong-effect scenario, almost all initial data sets already meet the rule before any additional measurements are selected.

In the weak-effect scenario, approximately 50\,\% of the initial data sets meet the stopping rule. Thus, these effect detections are already apparent at step~$0$, before any additional measurement times are selected. The proportion of runs meeting the rule increases over the subsequent steps and reaches at least 80\,\% for all design approaches at the final analysis. The D-optimal variant with $\bm\theta_{\mathcal{D}}=(\lambda_1,\delta,x_2(0))$ and the late sampling scheme show the highest detection frequencies over the course of the experiment, whereas the three PL-based variants are ranked lowest.

In the no-effect scenario, meeting the stopping rule constitutes a false-positive classification. Thus, low frequencies are beneficial here. At step~$0$, the false-positive proportions are at 4\,\%. At subsequent steps, these proportions remain similar or decreased for most design approaches. For the PL-based variants, however, they increase at some later steps, reaching up to 13\,\%. These percentages describe false positives at individual analyses, not the proportion of sequential experiments with at least one false-positive classification.

\section{Discussion and conclusion}\label{sec:discussion}

Nonlinear ODE models are widely used to describe dynamic processes across many fields. In resource-intensive experiments, carefully selecting meaningful measurement time points is essential for making efficient use of experimental resources and obtaining reliable insights into such processes.

In that context, commonly used information criteria for experimental design are based on the FIM, whose computation relies on local sensitivities of the model predictions with respect to the parameters. The resulting covariance approximation may inadequately characterise parameter uncertainty for nonlinear models when few observations are available. In contrast, PLs can reveal features such as asymmetry and unbounded confidence intervals that a local approximation may miss. We therefore adapted two existing experimental design approaches, based on PLs and VPLs, to propose meaningful measurement times for nonlinear ODE models. The PL- and VPL-based approaches as well as FIM-based criteria nevertheless require an initial estimate. We therefore embedded them in a sequential procedure that uses the available data to select additional measurement times and updates the parameter estimates as new observations become available. A stopping rule determines whether the experiment stops before a pre-specified maximum number of sequential steps is reached.

In a simulation study motivated by preclinical gene knockout experiments in acute leukaemia, we compared the PL- and VPL-based approaches with an FIM-based D-optimal design and two heuristic strategies: late sampling and even sampling. We used a two-dimensional logistic growth model to describe the dynamics of a modified and a control cell population under three ground truth scenarios: no, weak, and strong knockout effects. We assessed the approaches in terms of numerical stability, allocation of proposed measurement times, reduction in parameter uncertainty, and how often they met the stopping rule based on the model parameter~$\delta$ for detecting a growth-inhibiting effect. The approaches that performed best on one objective did not necessarily perform best on the other.

The PL-based variants were numerically robust in our simulations: none required a restart. In the weak- and no-effect scenarios, the computation of the D-optimal design sometimes failed to converge, while the VPL-based approach sometimes yielded unbounded validation confidence intervals. These failures may be related to limited information about the growth parameter~$\lambda_1$, which was structurally non-identifiable in the no-effect scenario and poorly practically identifiable in the weak-effect scenario.
The PL-based approach is also computationally faster in our implementation, particularly when selecting one measurement time per sequential step ($n_{\mathrm{opt}}=1$). In this setting, the PL-based approach evaluates model predictions on the candidate grid, whereas the D-optimal design requires numerical optimisation and the VPL-based approach requires repeated parameter estimation. Selecting several times jointly increases the computational cost per step, but fewer steps are needed to allocate the same total number of measurements. The overall computational cost therefore depends on both the cost per step and the number of steps.

Furthermore, the PL-based approach was advantageous in reducing parameter uncertainty over the course of a sequential experiment, particularly in the weak- and no-effect scenarios. In these scenarios, some PL-based variants yielded finite confidence intervals for the growth-rate difference~$\delta$ in enough runs to report mean interval lengths, whereas the other approaches did so less consistently. Once enough finite intervals were available within a sequential experiment, their mean lengths mainly decreased over the remaining steps for the PL-based variants. In the strong-effect scenario, PL-based and D-optimal variants as well as the VPL-based approach performed similarly well in reducing parameter uncertainty for the parameters~$\delta$ and~$\lambda_1$. Thus, the advantage of the PL-based approach was most apparent when the available data provided limited information about~$\delta$, rather than across all parameters and scenarios.

The comparison based on the effect detection rule gave a different ranking, particularly in the weak- and no-effect scenarios. In the weak-effect scenario, the PL-based variants detected effects in fewer runs than the other approaches across the sequential steps. In the no-effect scenario, the PL-based variants yielded the highest false-positive proportions. These are results for each individual step: they do not establish which approach would stop earliest, or how often an experiment would ever yield a false-positive classification. One possible explanation for the lower detection frequencies of the PL-based variants in the weak effect scenario is their tendency to allocate some measurements near the beginning of the time window. When candidate times exhibit the same width of the range of predicted trajectories, our implementation selects the earliest of them. Future work could examine whether selecting a later measurement time when several candidates have the same width affects effect detection or parameter uncertainty. The present comparison does not establish whether the selection of early measurement times contributed to the observed differences in detection or false-positive frequencies.

For the sequential assessment, we used PL-based confidence intervals with adapted confidence thresholds across steps for a pre-specified maximum number of sequential steps. We obtained these Pocock-inspired thresholds by applying a Cantelli-based adjustment to the nominal significance level applied at each analysis of a classical two-sided Pocock reference design. We chose this constant boundary shape because applying the same adjustment to smaller nominal levels at early steps, such as those from an O'Brien--Fleming \citep{OBrien1979} or Wang-Tsiatis reference design \citep{Wang1987}, yields thresholds so large that the computation of the confidence intervals is infeasible. The overall type~I error rate of the classical reference design does not automatically carry over to the adapted rule. Future work could calibrate the thresholds using simulations of the full sequential procedure under plausible null configurations and validate them in an independent set of simulations. Such a calibration should target the probability of ever declaring a positive effect under the null, since our stopping rule is directional. A separate extension would be to develop a futility rule for experiments unlikely to meet the stopping rule by the final analysis.

All three model-based approaches use information from an initial data set to select the first additional measurement times. Prior-based designs offer an alternative when preliminary data is unavailable or costly to generate: they replace the need for initial estimates with the need to specify plausible parameter distributions. For example, \cite{Qi2026} consider a design based on Sobol' indices and report no substantial differences in parameter estimation relative to a D-optimal design under independent and identically distributed measurement errors. Our simulations also illustrate that the initial data has value beyond supplying parameter estimates: when the effect is strong, they may already provide sufficient evidence to meet the stopping rule for efficacy.

Within the scope of this work, we presented our adapted design approaches for a model framework with a single scalar-valued observable. In Appendix~\ref{app:results_s3}, we outline an extension of the PL- and VPL-based approaches to multiple observables. For each approach, the extension would compute a design score separately for each observable and then combine the scores to select measurement times. Future work could assess how it performs, particularly when observables are measured on different scales or their measurement errors are correlated.

In conclusion, the choice of a strategy for selecting measurement times should reflect the primary objective of the experiment. Our simulations illustrate that a strategy that improves parameter estimation need not be the one that best supports experimental evaluation. A sequential design offers the possibility of ending data collection once a pre-specified stopping rule is met, rather than using the full measurement budget. Our study can help researchers choose and evaluate measurement-time strategies for resource-intensive experiments modelled by nonlinear ODEs, whether the priority is to improve parameter estimates or to support an early decision.

\section*{CRediT authorship contribution statement}
\textbf{Julian Wäsche:}  Conceptualisation, Formal analysis, Methodology, Visualisation, Writing - original draft, Writing - review and editing. \textbf{Christiane Fuchs:} Conceptualisation, Funding acquisition, Supervision, Writing - review and editing.

\section*{Declaration of competing interest}
The authors declare that they have no known competing financial interests or personal relationships that could have appeared to influence the work reported in this paper.

\section*{Declaration of generative AI and AI-assisted technologies in the manuscript preparation process}
During the preparation of this work the authors used ChatGPT (OpenAI, GPT-6.2 Sol) to refine text and code and to check references. After using this tool, the authors reviewed and edited the content as needed and take full responsibility for the content of the published article.

\section*{Funding}
This work was supported by the German Federal Ministry of Research, Technology and Space (BMFTR) [grant number 16DKWN112A]. The responsibility for the content of this publication lies solely with the author(s). Co‑funded by the European Union -- NextGenerationEU.

\section*{Code and data availability}
The \textsf{R} code used to perform the simulation study and to reproduce all results is openly available at \url{https://github.com/fuchslab/Design_approaches_for_ODE_models} (DOI: 10.5281/zenodo.25387324). No experimental data was generated in this study.

\bibliographystyle{plainnat}
\bibliography{bibliography}

@misc{Waesche2026,
  author = {W{\"a}sche, Julian and Ludwig, Romina and Jeremias, Irmela and Fuchs, Christiane},
  title  = {Dynamic modelling and evaluation of preclinical trials in acute leukaemia},
  year   = {2026},
  note   = {arXiv preprint arXiv:2601.22971},
  doi    = {10.48550/arXiv.2601.22971},
}

@article{Gilmour2012,
   author = {Steven G. Gilmour and Luzia A. Trinca},
   doi = {10.1111/j.1467-9876.2011.01000.x},
   number = {3},
   journal = {Journal of the Royal Statistical Society: Series C (Applied Statistics)},
   pages = {345-401},
   title = {Optimum design of experiments for statistical inference},
   volume = {61},
   year = {2012},
}

@article{Overstall2020,
   author = {Antony M. Overstall and David C. Woods and Ben M. Parker},
   doi = {10.1080/01621459.2019.1617154},
   number = {530},
   journal = {Journal of the American Statistical Association},
   pages = {583-598},
   title = {Bayesian optimal design for ordinary differential equation models with application in biological science},
   volume = {115},
   year = {2020},
}

@Manual{gsDesign,
  title = {{gsDesign}: {G}roup sequential design},
  author = {Keaven Anderson},
  year = {2026},
  note = {{R} package version 3.11.0},
  doi = {10.32614/CRAN.package.gsDesign},
}

@Manual{Rsoftware,
  title = {{R}: {A} language and environment for statistical computing},
  author = {{R Core Team}},
  organization = {R Foundation for Statistical Computing},
  address = {Vienna},
  year = {2025},
  url = {https://www.R-project.org/},
}

@Manual{numDeriv,
   title = {{numDeriv}: {A}ccurate numerical derivatives},
   author = {Paul Gilbert and Ravi Varadhan},
   year = {2019},
   note = {{R} package version 2016.8.1.1},
   doi = {10.32614/CRAN.package.numDeriv},
}

@Manual{lhs,
   title = {{lhs}: {L}atin hypercube samples},
   author = {Rob Carnell},
   year = {2026},
   note = {{R} package version 1.3.0},
   doi = {10.32614/CRAN.package.lhs},
}

@article{OBrien1979,
   author = {Peter C. O'Brien and Thomas R. Fleming},
   doi = {10.2307/2530245},
   number = {3},
   journal = {Biometrics},
   pages = {549-556},
   title = {A multiple testing procedure for clinical trials},
   volume = {35},
   year = {1979},
}

@article{Wang1987,
   author = {Samuel K. Wang and Anastasios A. Tsiatis},
   doi = {10.2307/2531959},
   number = {1},
   journal = {Biometrics},
   pages = {193-199},
   title = {Approximately optimal one-parameter boundaries for group sequential trials},
   volume = {43},
   year = {1987},
}

@article{Kaschek2019,
    title = {Dynamic modeling, parameter estimation, and uncertainty analysis in {R}},
    year = {2019},
    journal = {Journal of Statistical Software},
    author = {Kaschek, Daniel and Mader, Wolfgang and Kaschek, Mirjam Fehling and Rosenblatt, Marcus and Timmer, Jens},
    number = {10},
    volume = {88},
    doi = {10.18637/jss.v088.i10},
    pages = {1-32}
}

@article{Terejanu2012,
   author = {Gabriel Terejanu and Rochan R. Upadhyay and Kenji Miki},
   doi = {10.1016/j.expthermflusci.2011.09.012},
   journal = {Experimental Thermal and Fluid Science},
   pages = {178-193},
   title = {Bayesian experimental design for the active nitridation of graphite by atomic nitrogen},
   volume = {36},
   year = {2012},
}

@article{Pocock1977,
   author = {Stuart J. Pocock},
   doi = {10.1093/biomet/64.2.191},
   number = {2},
   journal = {Biometrika},
   pages = {191-199},
   title = {Group sequential methods in the design and analysis of clinical trials},
   volume = {64},
   year = {1977}
}

@book{Atkinson2007,
   author = {Anthony C. Atkinson and Alexander N. Donev and Randall D. Tobias},
   address = {Oxford},
   publisher = {Oxford University Press},
   title = {Optimum experimental designs, with {SAS}},
   year = {2007}, 
   doi = {10.1093/oso/9780199296590.001.0001}
}

@article{Bahrami2023,
   author = {Ehsan Bahrami and Jan Philipp Schmid and Vindi Jurinovic and Martin Becker and Anna Katharina Wirth and Romina Ludwig and Sophie Kreissig and Tania Vanessa Duque Angel and Diana Amend and Katharina Hunt and Rupert {\"O}llinger and Roland Rad and Joris Maximilian Frenz and Maria Solovey and Frank Ziemann and Matthias Mann and Binje Vick and Christian Wichmann and Tobias Herold and Ashok Kumar Jayavelu and Irmela Jeremias},
   doi = {10.1186/s12943-023-01803-0},
   pages = {107},
   journal = {Molecular Cancer},
   title = {{Combined proteomics and CRISPR‒Cas9 screens in PDX identify ADAM10 as essential for leukemia in vivo}},
   volume = {22},
   year = {2023}
}

@article{Bandara2009,
   author = {Samuel Bandara and Johannes P. Schl{\"o}der and Roland Eils and Hans Georg Bock and Tobias Meyer},
   doi = {10.1371/journal.pcbi.1000558},
   number = {11},
   journal = {PLoS Computational Biology},
   title = {Optimal experimental design for parameter estimation of a cell signaling model},
   volume = {5},
   year = {2009},
   pages = {e1000558}
}

@article{Banga2008,
   author = {Julio R. Banga and Eva Balsa-Canto},
   journal = {Essays in Biochemistry},
   pages = {195-209},
   title = {Parameter estimation and optimal experimental design},
   volume = {45},
   year = {2008}, 
   doi = {10.1042/bse0450195}
}

@article{Bauer2000,
   author = {Irene Bauer and Hans Georg Bock and Stefan K{\"o}rkel and Johannes P. Schl{\"o}der},
   journal = {Journal of Computational and Applied Mathematics},
   pages = {1-25},
   title = {{Numerical methods for optimum experimental design in DAE systems}},
   volume = {120},
   number = {1-2},
   year = {2000},
   doi = {10.1016/S0377-0427(00)00300-9}
}

@incollection{Bock2013,
  author    = {Bock, Hans Georg and K{\"o}rkel, Stefan and Schl{\"o}der, Johannes P.},
  title     = {Parameter estimation and optimum experimental design for differential equation models},
  booktitle = {Model based parameter estimation: {T}heory and applications},
  editor    = {Bock, Hans Georg and Carraro, Thomas and J{\"a}ger, Willi and K{\"o}rkel, Stefan and Rannacher, Rolf and Schl{\"o}der, Johannes P.},
  series    = {Contributions in Mathematical and Computational Sciences},
  volume    = {4},
  pages     = {1-30},
  publisher = {Springer},
  address   = {Berlin},
  year      = {2013},
  doi       = {10.1007/978-3-642-30367-8_1}
}

@article{Box1959,
   author = {George E. P. Box and Harold L. Lucas},
   doi = {10.2307/2332810},
   number = {1-2},
   journal = {Biometrika},
   pages = {77-90},
   title = {Design of experiments in non-linear situations},
   volume = {46},
   year = {1959}
}

@article{Cao2006,
   author = {Yang Cao and Daniel T. Gillespie and Linda R. Petzold},
   doi = {10.1063/1.2159468},
   number = {4},
   journal = {Journal of Chemical Physics},
   title = {Efficient step size selection for the tau-leaping simulation method},
   volume = {124},
   year = {2006},
   pages = {044109}
}

@article{Duffull2005,
   author = {Stephen Duffull and Tim Waterhouse and John Eccleston},
   doi = {10.1007/s10928-005-0034-2},
   number = {3-4},
   journal = {Journal of Pharmacokinetics and Pharmacodynamics},
   pages = {441-457},
   title = {Some considerations on the design of population pharmacokinetic studies},
   volume = {32},
   year = {2005}
}

@book{Fedorov2014,
   author = {Valerii V. Fedorov and Sergei L. Leonov},
   address = {Boca Raton},
   publisher = {Chapman {\&} Hall/CRC},
   title = {Optimal design for nonlinear response models},
   year = {2014}, 
   doi = {10.1201/b15054}
}

@article{Franceschini2008,
   author = {Gaia Franceschini and Sandro Macchietto},
   doi = {10.1016/j.ces.2007.11.034},
   number = {19},
   journal = {Chemical Engineering Science},
   pages = {4846-4872},
   title = {Model-based design of experiments for parameter precision: {S}tate of the art},
   volume = {63},
   year = {2008}
}

@article{Ghalandary2023,
   author = {Maryam Ghalandary and Yuqiao Gao and Diana Amend and Ginte Kutkaite and Binje Vick and Karsten Spiekermann and Maja Rothenberg-Thurley and Klaus H. Metzeler and Anetta Marcinek and Marion Subklewe and Michael P. Menden and Vindi Jurinovic and Ehsan Bahrami and Irmela Jeremias},
   doi = {10.1182/blood.2022016411},
   number = {8},
   journal = {Blood},
   pages = {955-960},
   title = {{WT1 and DNMT3A play essential roles in the growth of certain patient AML cells in mice}},
   volume = {141},
   year = {2023}
}

@article{Gillespie1976,
   author = {Daniel T. Gillespie},
   doi = {10.1016/0021-9991(76)90041-3},
   journal = {Journal of Computational Physics},
   pages = {403-434},
   title = {A general method for numerically simulating the stochastic time evolution of coupled chemical reactions},
   volume = {22},
   year = {1976},
   number = {4}
}

@article{Gillespie1977,
   author = {Daniel T. Gillespie},
   doi = {10.1021/j100540a008},
   number = {25},
   journal = {The Journal of Physical Chemistry},
   pages = {2340-2361},
   title = {Exact stochastic simulation of coupled chemical reactions},
   volume = {81},
   year = {1977}
}

@book{Jennison2025,
   author = {Christopher Jennison and Bruce W. Turnbull},
   address = {Boca Raton},
   doi = {10.1201/9781584888482},
   edition = {Second},
   publisher = {Chapman {\&} Hall/CRC},
   title = {Group sequential and adaptive methods for clinical trials},
   year = {2025}
}

@phdthesis{Koerkel2002,
   author = {Stefan K{\"o}rkel},
   address = {Heidelberg},
   school = {Ruprecht-Karls-Universit{\"a}t Heidelberg},
   title = {{Numerische Methoden f{\"u}r Optimale Versuchsplanungsprobleme bei nichtlinearen DAE-Modellen}},
   year = {2002}
}

@article{Kreutz2009,
   author = {Clemens Kreutz and Jens Timmer},
   doi = {10.1111/j.1742-4658.2008.06843.x},
   number = {4},
   journal = {FEBS Journal},
   pages = {923-942},
   title = {Systems biology: {E}xperimental design},
   volume = {276},
   year = {2009}
}

@article{Kreutz2012,
   author = {Clemens Kreutz and Andreas Raue and Jens Timmer},
   pages = {120},
   journal = {BMC Systems Biology},
   title = {Likelihood based observability analysis and confidence intervals for predictions of dynamic models},
   volume = {6},
   year = {2012},
   doi = {10.1186/1752-0509-6-120}
}

@article{Kutalik2004,
   author = {Zoltan Kutalik and Kwang-Hyun Cho and Steve V. Gordon and Olaf Wolkenhauer},
   doi = {10.1016/j.biosystems.2004.03.007},
   number = {1-3},
   journal = {Biosystems},
   pages = {43-55},
   title = {Optimal sampling time selection for parameter estimation in dynamic pathway modelling},
   volume = {75},
   year = {2004}
}

@article{Liepe2013,
   author = {Juliane Liepe and Sarah Filippi and Michał Komorowski and Michael P.H. Stumpf},
   doi = {10.1371/journal.pcbi.1002888},
   number = {1},
   journal = {PLoS Computational Biology},
   title = {Maximizing the information content of experiments in systems biology},
   volume = {9},
   year = {2013},
   pages = {e1002888}
}

@article{Litwin2022,
   author = {Tim Litwin and Jens Timmer and Clemens Kreutz},
   doi = {10.3389/fmolb.2022.800856},
   journal = {Frontiers in Molecular Biosciences},
   title = {Optimal experimental design based on two-dimensional likelihood profiles},
   volume = {9},
   year = {2022},
   pages = {800856}
}

@article{Manesso2017,
   author = {Erica Manesso and Srinath Sridharan and Rudiyanto Gunawan},
   doi = {10.3390/pr5040063},
   number = {4},
   journal = {Processes},
   title = {Multi-objective optimization of experiments using curvature and {F}isher information matrix},
   volume = {5},
   year = {2017},
   pages ={63}
}

@article{Mao2025,
   author = {Yicheng Mao and Roselinde Kessels and Tom van der Zanden},
   doi = {10.1016/j.jocm.2025.100551},
   journal = {Journal of Choice Modelling},
   title = {Constructing {B}ayesian optimal designs for discrete choice experiments by simulated annealing},
   volume = {55},
   year = {2025},
   pages = {100551}
}

@book{Montgomery2020,
   author = {Douglas C. Montgomery},
   address = {Hoboken, NJ},
   edition = {Tenth},
   publisher = {John Wiley {\&} Sons},
   title = {Design and analysis of experiments},
   year = {2020}
}

@Manual{Pineda-Krch2022,
    title = {{GillespieSSA}: {G}illespie's stochastic simulation algorithm ({SSA})},
    author = {Mario Pineda-Krch and Robrecht Cannoodt},
    year = {2022},
    note = {{R} package version 0.6.2},
    doi = {10.32614/CRAN.package.GillespieSSA},
}

@article{Pronzato2008,
   author = {Luc Pronzato},
   doi = {10.1016/j.automatica.2007.05.016},
   number = {2},
   journal = {Automatica},
   pages = {303-325},
   title = {Optimal experimental design and some related control problems},
   volume = {44},
   year = {2008}
}

@book{Pukelsheim2006,
   author = {Friedrich Pukelsheim},
   address = {Philadelphia},
   publisher = {Society for Industrial and Applied Mathematics},
   title = {Optimal design of experiments},
   series    = {Classics in Applied Mathematics},
   volume    = {50},
   year = {2006},
   doi = {10.1137/1.9780898719109}
}

@article{Qi2026,
   author = {Jie Qi and Ruth E. Baker},
   doi = {10.1016/j.mbs.2025.109571},
   journal = {Mathematical Biosciences},
   title = {Optimal experimental design for parameter estimation in the presence of observation noise},
   volume = {392},
   year = {2026},
   pages = {109571}
}

@article{Raue2009,
   author = {Andreas Raue and Clemens Kreutz and Thomas Maiwald and Julie Bachmann and Marcel Schilling and Ursula Klingm{\"u}ller and Jens Timmer},
   doi = {10.1093/bioinformatics/btp358},
   number = {15},
   journal = {Bioinformatics},
   pages = {1923-1929},
   title = {Structural and practical identifiability analysis of partially observed dynamical models by exploiting the profile likelihood},
   volume = {25},
   year = {2009}
}

@article{Raue2010,
   author = {Andreas Raue and Verena Becker and Ursula Klingm{\"u}ller and Jens Timmer},
   doi = {10.1063/1.3528102},
   number = {4},
   journal = {Chaos},
   title = {Identifiability and observability analysis for experimental design in nonlinear dynamical models},
   volume = {20},
   year = {2010},
   pages = {045105}
}

@article{Rodriguez-Diaz2014,
   author = {Juan M. Rodríguez-Díaz and Guillermo Sánchez-León},
   doi = {10.1002/bimj.201300145},
   number = {5},
   journal = {Biometrical Journal},
   pages = {886-900},
   title = {Design optimality for models defined by a system of ordinary differential equations},
   volume = {56},
   year = {2014}
}

@article{Sager2013,
   author = {Sebastian Sager},
   doi = {10.1137/110835098},
   number = {4},
   journal = {SIAM Journal on Control and Optimization},
   pages = {3181-3207},
   title = {Sampling decisions in optimum experimental design in the light of {P}ontryagin's maximum principle},
   volume = {51},
   year = {2013}
}

@article{Sertkaya2016,
   author = {Aylin Sertkaya and Hui Hsing Wong and Amber Jessup and Trinidad Beleche},
   doi = {10.1177/1740774515625964},
   number = {2},
   journal = {Clinical Trials},
   pages = {117-126},
   title = {Key cost drivers of pharmaceutical clinical trials in the {U}nited {S}tates},
   volume = {13},
   year = {2016}
}

@article{Steiert2012,
   author = {Bernhard Steiert and Andreas Raue and Jens Timmer and Clemens Kreutz},
   doi = {10.1371/journal.pone.0040052},
   number = {7},
   journal = {PLoS ONE},
   title = {Experimental design for parameter estimation of gene regulatory networks},
   volume = {7},
   year = {2012}, 
   pages = {e40052}
}

@book{Strogatz2018,
   author = {Steven H. Strogatz},
   address = {Boca Raton},
   edition = {Second},
   publisher = {CRC Press},
   title = {Nonlinear dynamics and chaos: {W}ith applications to physics, biology, chemistry, and engineering},
   year = {2018},
   doi = {10.1201/9780429492563}
}

@article{Toensing2023,
   author = {Christian T{\"o}nsing and Bernhard Steiert and Jens Timmer and Clemens Kreutz},
   doi = {10.1371/journal.pcbi.1011417},
   number = {9},
   journal = {PLoS Computational Biology},
   title = {Likelihood-ratio test statistic for the finite-sample case in nonlinear ordinary differential equation models},
   volume = {19},
   year = {2023}, 
   pages = {e1011417}
}

@article{Wieland2021,
   author = {Franz G. Wieland and Adrian L. Hauber and Marcus Rosenblatt and Christian T{\"o}nsing and Jens Timmer},
   doi = {10.1016/j.coisb.2021.03.005},
   journal = {Current Opinion in Systems Biology},
   pages = {60-69},
   title = {On structural and practical identifiability},
   volume = {25},
   year = {2021}
}

@book{Wilkinson2019,
   author = {Darren J. Wilkinson},
   address = {Boca Raton},
   edition = {Third},
   publisher = {Chapman {\&} Hall/CRC},
   title = {Stochastic modelling for systems biology},
   year = {2019}, 
   doi = {10.1201/9781351000918}
}

\appendix
\counterwithin{equation}{section}
\counterwithin{figure}{section}
\counterwithin{table}{section}

\section{Extensions of design approaches to multiple observables}\label{sec:extensions}

We outline extensions of the PL- and VPL-based approaches described in Sections~\ref{sec:design_pl} and~\ref{sec:design_vpl} for a vector-valued observable $\bm h=(h_1,\dots,h_M)^{\mathrm T}$. We assume that all~$M$ components are measured at a selected measurement time~$t\ge0$ simultaneously. We define the measurement vector by
\begin{align}\label{app:multi_observable}
    \bm Y(t)
    =\bm h(\bm x(t),\bm\theta)+\bm\varepsilon(t),
    \qquad
    \bm\varepsilon(t)\sim\mathcal N(\bm 0,\bm\Sigma),
\end{align}
where $\bm\Sigma=\mathrm{diag}(\sigma_1^2,\dots,\sigma_M^2)\in\mathbb{R}^{M\times M}$ and $\sigma_m>0$ for $m=1,\dots,M$. We assume that the error components~$\varepsilon_m(t)$ are independent across measurement times and across their components within each measurement occasion. But their variances may differ between components. All parameters from the ODE model~\eqref{basics:ode_general} and from Equation~\eqref{app:multi_observable} are collected in the parameter vector $\bm\theta\in\mathbb{R}^p$.

We assume that data~$\bm y$ consists of~$n\in\mathbb{N}$ measurement occasions. Let~$y_{im}$ denote the observed value of~$h_m$ from measurement occasion~$i$ at time~$t_i$. The log-likelihood is
\begin{align*}
    \ell(\bm\theta|\bm y)
    =\sum_{i=1}^{n}\sum_{m=1}^{M}
    \log\phi\left(
        y_{im}\left| h_m(\bm x(t_i),\bm\theta),\sigma_m^2
    \right.\right),
\end{align*}
where~$\phi$ denotes the density of the normal distribution as in Section~\ref{sec:statistics}. The extensions of both the PL- and VPL-based approaches use this likelihood to estimate model parameters for all available observations.

\subsection{Profile likelihood-based design approach}\label{sec:design_pl_extension}

For each parameter of interest $\theta_{d_j}$, $j=1,\dots,p_{\mathcal D}$, and the corresponding points~$q$ from the representative finite subset of the confidence interval $\mathrm{CI}\left(\theta_{d_j};\Delta_{\alpha}^{\mathrm{Cant}}\right)$, we consider predictions for the observable~$h_m$ defined by
\begin{align*}
    \eta_{h_m,d_j,q}(t)=h_m\left(\bm x(t), \hat{\bm\theta}(\theta_{d_j}=q)\right).
\end{align*}
Analogously to Section~\ref{sec:design_pl}, we compute the standardised width of the range of predicted trajectories for~$h_m$ as
\begin{align*}
    R(h_m,\tau_g)=
    \frac{\max_{d_j,q} \eta_{h_m,d_j,q}(\tau_g) - \min_{d_j,q} \eta_{h_m,d_j,q}(\tau_g)}
    {\bar{\eta}_{h_m}(\tau_g)}
\end{align*}
at each candidate time~$\tau_g$ from $\bm\tau=(\tau_1,\dots,\tau_G)$. As time point for an additional measurement, the candidate time~$\tau_g$ that maximises the aggregate score
\begin{align*}
    R(\tau_g)=\sum_{m=1}^M R(h_m,\tau_g)
\end{align*}
is selected. 
For $n_{\mathrm{opt}}>1$, we extend the procedure in Section~\ref{sec:design_pl} by augmenting each hypothetical data set with a complete observation vector at the most recently selected time. One way to construct these vectors is to form a grid of plausible values for each observable and randomly combine values from the componentwise grids. We re-estimate the parameters to each enlarged data set and average the resulting aggregate scores to select the next measurement time.

\subsection{Validation profile likelihood-based design approach}\label{sec:design_vpl_extension}

We denote a measurement of the observable~$h_m$ at time point~$t$ by~$z_m$. The VPL for~$h_m$ is thus defined by
\begin{align*}
    \mathrm{VPL}_{h_m}(z_m|\bm y_{\mathrm{obs}})=\max_{\bm\theta}\ell\left(\bm\theta\left|z_m,\bm y_{\mathrm{obs}}\right.\right),\quad z_m\in\mathbb{R}.
\end{align*}
Let $\hat z_m(t)=h_m(\bm x(t),\hat{\bm\theta})$ be the prediction based on the vector of parameter estimates~$\hat{\bm\theta}$ for~$y_{\mathrm{obs}}$. The corresponding validation confidence interval is
\begin{align*}
	\mathrm{VCI}_{h_m,t,1-\alpha}(\bm y_{\mathrm{obs}})
    =\left\{z_m\left|
    2\cdot\left(
    \ell\left(\left.\hat{\bm\theta}\right|\hat z_m(t),\bm y_{\mathrm{obs}}\right) -
    \mathrm{VPL}_{h_m}(z_m|\bm y_{\mathrm{obs}})\right) 
    \le\Delta_{\alpha}^{\chi_1^2}\right.\right\}.
\end{align*}
We compute validation confidence intervals for each observable~$h_m$ and each candidate grid point~$\tau_g$. The candidate point that maximises the aggregate score is selected as additional measurement time. The aggregate score is defined by the sum of the validation confidence interval lengths of all observables~$h_m$, i.\,e.\
\begin{align*}
    L(\tau_g)=\sum_{m=1}^M\mathrm{length}\left(\mathrm{VCI}_{h_m,t,1-\alpha}(\bm y_{\mathrm{obs}})\right).
\end{align*}
For $n_{\mathrm{opt}}>1$, we use the same augmentation procedure as for the extension of the PL-based approach, but construct the componentwise grids for the observables from the validation confidence intervals at the most recently selected time. The aggregate score is recomputed for each enlarged data set and averaged to select the next measurement time.

\section{Pocock-inspired thresholds for PL-based confidence intervals}\label{app:ci_cantelli_pocock}

A classical Pocock design uses the same critical value across~$S+1$ repeated significance tests, for example, for group sequential experiments \citep{Pocock1977,Jennison2025}. For a two-sided design, the critical value~$z_{\mathrm{Poc}(S+1)}$ is chosen so that the probability of crossing either boundary at any analysis $s=0,1,\dots,S$ under the null hypothesis is $\alpha$, under the joint distribution assumed for the sequential test statistics. The corresponding nominal significance level applied at each analysis is
\begin{align*}
   \alpha_{\mathrm{Poc}(S+1)}
    = 2\cdot\left(1-\Phi\left(z_{\mathrm{Poc}(S+1)}\right)\right),
\end{align*} 
where~$\Phi$ denotes the standard normal cumulative distribution
function. Table~\ref{Table_3} gives the values
for a two-sided reference design with overall $\alpha=0.05$ for $(S+1)\in\{1,4,7\}$. They are generated with the \textsf{R} package \textsf{gsDesign} \citep[Version~3.11.0;][]{gsDesign}.

\begin{table}
\centering
    \caption{Classical two-sided Pocock critical values~$z_{\mathrm{Poc}(S+1)}$ for~$S+1$ planned analyses and an overall type~I error of $0.05$, the corresponding nominal significance levels applied at each analysis, and the Cantelli-adjusted thresholds $\Delta_{\alpha_{\mathrm{Poc}(S+1)}}^{\mathrm{Cant}}$. The final column shows the upper-tail probabilities of the $\chi_1^2$-distribution at the adjusted thresholds.}
	\begin{tabular}{ccccc}
			\toprule
			$S+1$ & $z_{\mathrm{Poc}(S+1)}$ & $\alpha_{\mathrm{Poc}(S+1)}$ & $\Delta_{\alpha_{\mathrm{Poc}(S+1)}}^{\mathrm{Cant}}$ & $\alpha_{\chi_1^2}$ \\ 
			\midrule
            $1$ & 1.9600 & 0.0500 & 7.1644 & 0.0074 \\
            $4$ & 2.3613 & 0.0182 & 11.3838 & 0.0007 \\	
			  $7$ & 2.4855 & 0.0129 & 13.3528 & 0.0003 \\	
            \bottomrule
	\end{tabular}
    \label{Table_3}
\end{table}

To construct the PL thresholds used in the stopping rule in Section~\ref{sec:evaluation_stopping}, we apply the Cantelli-based adjustment described by \cite{Toensing2023} to~$\alpha_{\mathrm{Poc}(S+1)}$. For a random variable $Z$ with mean $\mu\in\mathbb{R}$ and finite variance $v>0$, Cantelli's inequality yields
\begin{align*} 
    \mathbb{P}(Z\ge\mu+c)\le\frac{v}{v+c^2},\qquad c>0.
\end{align*}
As the difference of log-likelihoods in Equation~\eqref{basics:prof_lik_ci} is asymptotically $\chi_1^2$-distributed, we use the moments of the $\chi^2_1$-distribution as reference values, that is, $\mu=1$ and $v=2$. We set $2/(2+c^2)=\alpha_{\mathrm{Poc}(S+1)}$. This yields the threshold
\begin{align*}
    \Delta_{\alpha_{\mathrm{Poc}(S+1)}}^{\mathrm{Cant}}=1+\sqrt{\frac{2\cdot\left(1-\alpha_{\mathrm{Poc}(S+1)}\right)}{\alpha_{\mathrm{Poc}(S+1)}}}.
\end{align*}
We use $\Delta_{\alpha_{\mathrm{Poc}(S+1)}}^{\mathrm{Cant}}$ at every sequential step~$s$ to construct the PL-based confidence interval $\mathrm{CI}_s\left(\theta_{\mathrm{eval}};\Delta_{\alpha_{\mathrm{Poc}(S+1)}}^{\mathrm{Cant}}\right)$. The threshold depends on the pre-specified maximum number of analyses~$S+1$ but is constant across all analyses.

\section{Simulation study results for $S=3$}\label{app:results_s3}

\begin{table}
    \centering
    \caption{Numbers of simulation attempts (out of 100 each) restarted due to numerical failures for $S=3$ by design approach and knockout effect scenario. Counts are summed over the variants of the PL-approach and the D-optimal design.}
    \begin{tabular}{clccc}
        \toprule
        & & \multicolumn{3}{c}{Design approach} \\
        \cmidrule(lr){3-5}
        $S$ & Knockout effect & D-optimal  & PL-based & VPL-based \\
        \midrule
        3 & None     & 5 & 0 & 13 \\
        3 & Weak   & 6 &  0 & 2 \\
        3 & Strong &  0 &  0 &  0 \\
        \bottomrule
    \end{tabular}
\end{table}

\begin{figure}
	\centering
	\includegraphics[width=\textwidth]{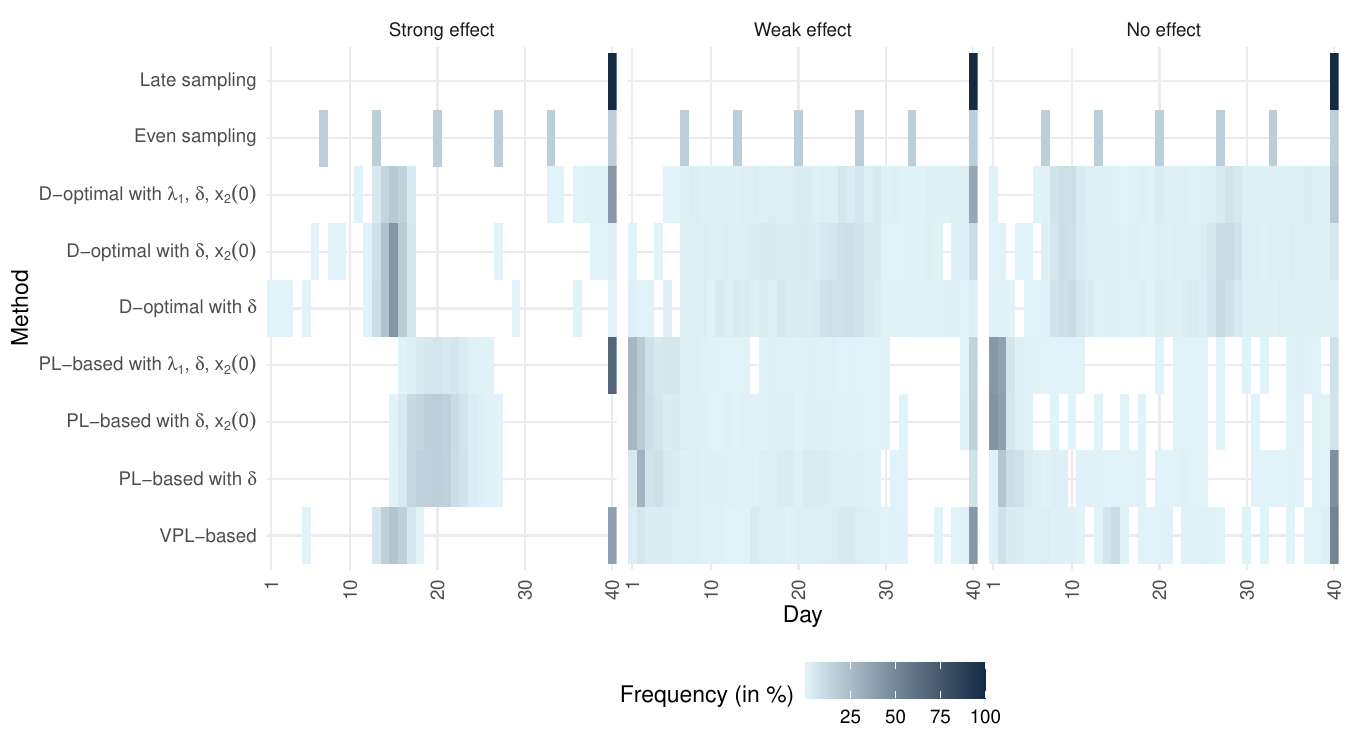}
	\caption{Relative frequencies of the allocated output measurement days for $S=3$ by design approach and underlying knockout effect scenario.}
\end{figure}

\begin{figure}
	\centering
	\includegraphics[width=\textwidth]{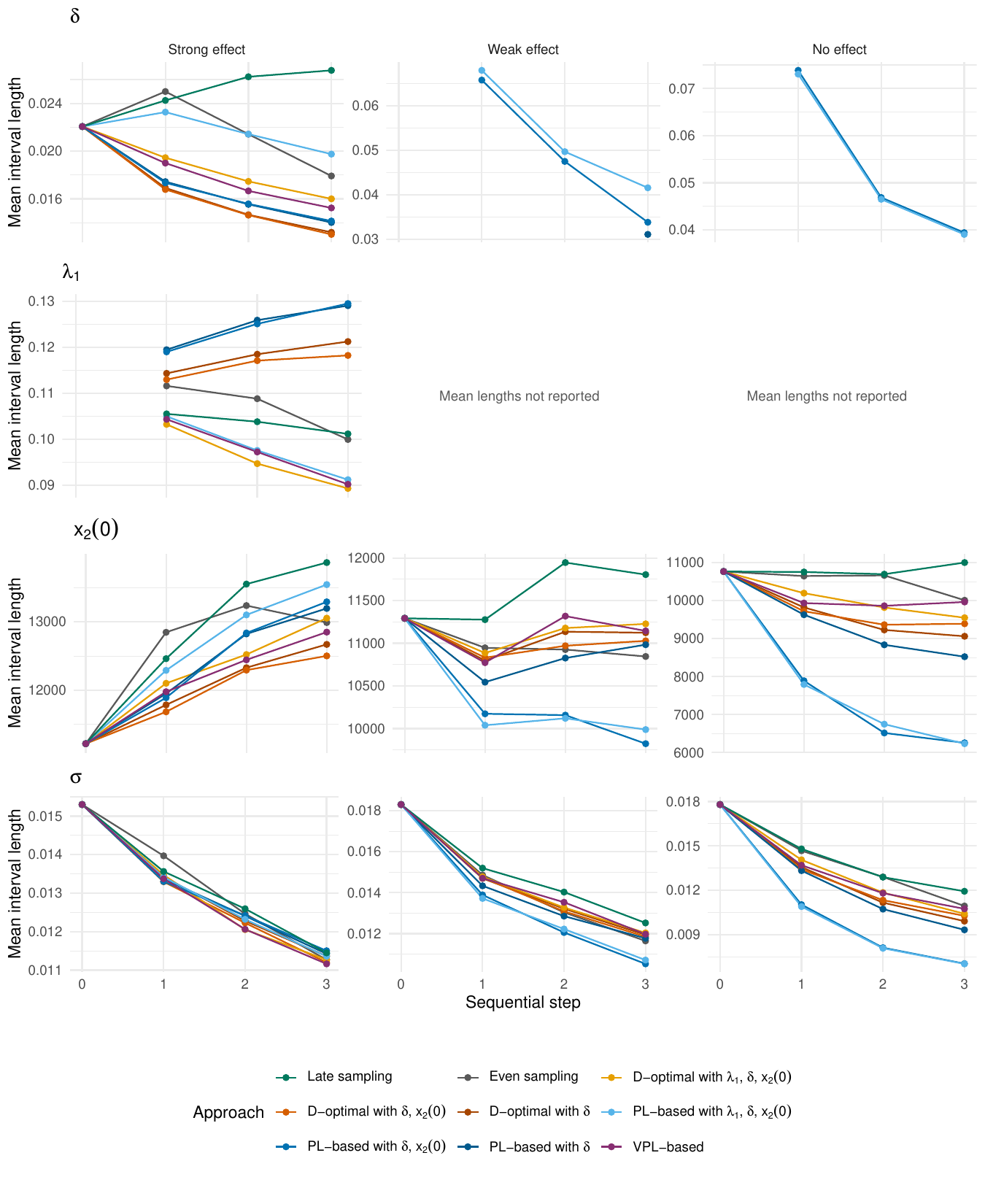}
	\caption{Mean of finite confidence interval lengths for~$\delta$, $\lambda_1$, $x_2(0)$, and~$\sigma$ by design approach and knockout effect scenario for $S=3$. Step~$0$ denotes the initial estimate. Means are omitted when more than five runs yield intervals of infinite length.}
\end{figure}

\begin{figure}
	\centering
	\includegraphics[width=\textwidth]{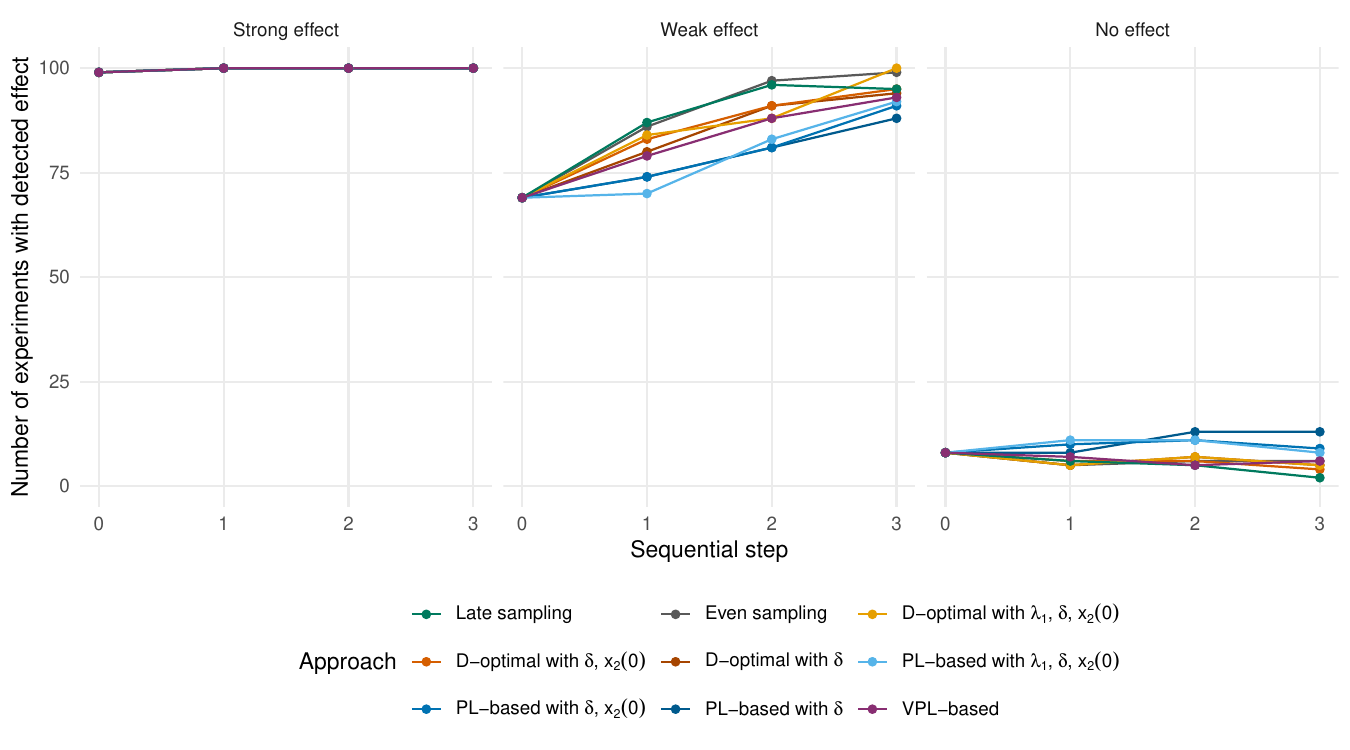}
	\caption{Number of simulated experiments meeting the effect detection rule at each planned analysis for $S=3$ by design approach and knockout effect scenario. Step~$0$ denotes the analysis of the initial data. Counts are reported for each sequential step rather than cumulatively.}
\end{figure}

\end{document}